\documentclass[letterpaper]{article}
\usepackage[T1]{fontenc}
\usepackage{lmodern,amsmath,amssymb,amsthm,booktabs,graphicx,xcolor,microtype}
\makeatletter
\renewcommand{\normalsize}{%
  \@setfontsize\normalsize{12pt}{14.5pt}%
  \abovedisplayskip=11pt plus 2pt minus 4pt
  \belowdisplayskip=\abovedisplayskip
  \abovedisplayshortskip=2pt plus 2pt
  \belowdisplayshortskip=7pt plus 2pt minus 3pt
  \let\@listi\@listI}
\makeatother
\normalsize

\renewcommand{\large}{\fontsize{14.4pt}{17pt}\selectfont}

\renewcommand{\LARGE}{\fontsize{20.74pt}{25pt}\selectfont}

\begingroup\fontencoding{T1}\fontfamily{lmr}\selectfont\endgroup
\DeclareFontShape{T1}{lmr}{m}{it}{<-> ec-lmri10}{}
\AtBeginDocument{%
  \begingroup\fontfamily{lmtt}\fontsize{10pt}{12pt}\selectfont\endgroup
  \DeclareFontShape{T1}{lmtt}{m}{n}{<-> ec-lmtt10}{}}
\usepackage[margin=1.04in,top=.88in,bottom=.89in]{geometry}
\usepackage[numbers,square,sort&compress]{natbib}

\usepackage[hidelinks]{hyperref}
\hypersetup{pdftitle={Calibrating regression and permutation tests for network spillovers},pdfauthor={Collin Free}}
\DeclareFontFamily{T1}{lmvector}{}
\DeclareFontShape{T1}{lmvector}{bx}{n}{<-> ec-lmbx10}{}
\SetMathAlphabet{\mathbf}{normal}{T1}{lmvector}{bx}{n}
\newtheorem{theorem}{Theorem}
\newtheorem{proposition}{Proposition}

\newtheorem{lemma}{Lemma}

\AddToHook{env/table/begin}{\setlength{\belowcaptionskip}{16pt}}
\title{\vspace{-1.4em}\bfseries Calibrating regression and permutation tests for network spillovers}
\author{Collin Free\thanks{\fontsize{10pt}{12pt}\selectfont\href{mailto:freeco@sas.upenn.edu}{\texttt{freeco@sas.upenn.edu}}}\\[-1pt]\normalsize Department of Mathematics, University of Pennsylvania}
\date{\normalsize December 29, 2026}
\begin{document}
\frenchspacing
\clubpenalty=3500\widowpenalty=3500\displaywidowpenalty=3500
\pdfbookmark[0]{Article}{article}
\maketitle
\vspace{-24pt}
\begin{abstract}\normalsize
A treatment can affect people who do not receive it. Such spillovers can make a program more or less beneficial than its effects on recipients alone would suggest. We test whether changing other units' assignments can affect a unit's outcome while it remains untreated. On a fixed network, we regress control outcomes on the fraction of treated neighbors, comparing units of the same degree. Individual heteroskedasticity-robust standard errors and exposure permutations can miss the same dependence between neighbors and between units who share a neighbor. The tests can agree on nearly every assignment and still reject too often or too seldom. Under independent Bernoulli assignment with a common treatment probability, we use all observed controls to correct the standard error or rescale the permutation distribution. We bound the error in rejection probability with both group means and variance estimated. For a normalized estimator, the bound has a constant uniform in the treatment probability. Accuracy still depends on the variation the design supplies. We replayed a Vietnamese legislative experiment on a pretreatment outcome. The nominal 5\% regression test rejected in 16.01\% of assignments. The correction reduced that rate to 4.98\%.
\end{abstract}

\section{Introduction}
During debate over Vietnam's 2019 Labor Code, \citet{malesky} sent National Assembly delegates briefings about the policy preferences of citizens or firms. An independent fair coin determined which version each selected delegate received. Consider a delegate who received the firms' views. If more colleagues in the same province had received the citizens' views, would that have changed whether the delegate spoke in favor of labor interests? Such a change would be a \emph{spillover}.

A delegate might raise an issue after a colleague brings it up, or stay silent because the colleague has already made the point. As \href{https://arxiv.org/pdf/2410.02727v6\#page=2}{Dal~Torrione et~al. (2026, preprint)} discuss, spillovers can reinforce or offset the benefits of a program, with consequences for how treatment should be allocated. Our tests look for evidence of spillovers. Estimating their direction and magnitude is a separate question.

Call the citizen briefing the treatment and recipients of the firm briefing the controls. Our null allows responses to one's own briefing. It says that changing others' briefings cannot affect a delegate who receives the firm briefing. A control's \emph{exposure} is the fraction of other briefing recipients in the province who received the citizen briefing. We regress speech on exposure among controls with the same number of peers. How much evidence does the slope provide against the null?

One approach uses the individual heteroskedasticity-robust standard error (HC0). Another shuffles exposures among controls with the same number of peers, since each has the same marginal exposure distribution. Consider two controls in a province with three briefing recipients. Their exposures are both one half or both zero, depending on the third person's assignment. A shuffle can replace just one of the two halves with a zero from another province. No assignment can do that while both remain controls. HC0 treats each delegate's contribution separately and overlooks the same dependence.

The two controls share a neighbor. Even on disjoint pairs, each person's assignment determines whether we use their outcome and enters their neighbor's exposure. For either kind of pair, the tests can reject too often when paired outcomes under control tend to lie on the same side of their respective group means, and too seldom when they tend to lie on opposite sides. Figure~\ref{fig:cycle} shows both possibilities on the same ring.

We study independent Bernoulli assignment with a common treatment probability. With every unit's outcome under control known, we could center outcomes at population group means and apply existing variance calculations for indirect effects \citep{huliwager,luliliu} (Section~\ref{sec:variancecomparison}). In practice, the same assignment selects the controls, determines their exposures, and supplies the observations for fitting both means and variance.

\enlargethispage{\baselineskip}
Our contribution has three parts. First, we quantify the chance that HC0 and the exposure permutation test disagree on the same assignment. This chance can vanish even when both rejection rates stay far from the nominal level. Second, we identify the covariance terms both tests miss and estimate them from all observed controls. This gives a corrected regression standard error and a rescaling of the permuted scores. Third, we bound the error in rejection probability with both means and variance estimated. Normalizing the contribution of edges with two controls gives a bound whose constant is uniform over treatment probabilities. Its size still depends on the assignment variance, which can be small when controls are scarce.

Conditional randomization tests give finite-sample guarantees by varying assignments while keeping the outcomes used for comparison known under the null \citep{athey,aronow,basse,puelz,hoshino,zhangzhao}. In Vietnam, fixing all controls fixes every briefing. One can reserve a subset for comparison or, following \href{https://arxiv.org/abs/2409.09243v3}{Zhong (2025, preprint)}, compare assignments on their common controls. Our correction retains all observed controls in exchange for approximate calibration.

\citet{borusyak} use counterfactual shocks for randomization inference under a constant-effect model. Here assignments play the role of shocks. Our null leaves treated outcomes unrestricted, so the outcome under control of a treated unit is generally unknown.

Sections~\ref{sec:theory} and~\ref{sec:calibration} explain why the two tests can agree and still be miscalibrated. Sections~\ref{sec:direct} and~\ref{sec:accuracy} develop the corrections and study their accuracy and power. Sections~\ref{sec:vietnam} and~\ref{sec:social} apply the tests to the Vietnam and social-learning experiments. Section~\ref{sec:discussion} discusses interpretation and practical use. The \hyperlink{supplement.0}{supplement} contains the detailed proofs and calculations.

\section{The experiment and the tests}\label{sec:theory}
\subsection{What the null holds fixed}
Suppose \(n\) units are connected by a fixed, simple, undirected graph. Choose the edges before assignment to reflect a route by which treatment could reach another unit. In Section~\ref{sec:vietnam}, for example, two briefing recipients are neighbors if they belong to the same provincial delegation. Each unit independently receives treatment (\(Z_i=1\)) with known probability \(p\in(0,1)\), or serves as a control (\(Z_i=0\)) with probability \(q=1-p\). Write \(C_i=1-Z_i\) for the control indicator. Let \(N(i)\) be the neighbors of unit \(i\), \(d_i=|N(i)|\) its degree, and \(d_{\max}=\max_i d_i\) the maximum degree. We assume \(d_i\ge1\) and define exposure as the fraction of treated neighbors, \(E_i=d_i^{-1}\sum_{j\in N(i)}Z_j\). Thus a control with four neighbors, one of them treated, has exposure \(1/4\). Reassigning that neighbor to control reduces the exposure to zero.

Let \(\mathbf{Z}=(Z_1,\ldots,Z_n)^\top\) be the random assignment vector and \(\mathbf{z}\in\{0,1\}^n\) a possible assignment. Unit \(i\) has potential outcome \(Y_i(\mathbf{z})\) and observed outcome \(Y_i=Y_i(\mathbf{Z})\). Under the null of no spillover onto controls, each unit has a fixed outcome under control, its \emph{baseline} \(y_i\), such that
\begin{equation}
 Y_i(\mathbf{z})=y_i \quad\text{for every }i
 \text{ and every }\mathbf{z}\text{ such that }z_i=0 .
 \label{eq:controlnull}
\end{equation}
The null fails if two assignments leave a unit untreated but yield different outcomes for that unit. For binary outcomes, \href{https://arxiv.org/pdf/2410.13142v4\#page=13}{Choi (2025, preprint, Section~4.1)} studies the number of units for which this can happen. Equation~\eqref{eq:controlnull} says that this count is zero. Baselines may vary arbitrarily across units, and we observe them only for controls. The null leaves treated outcomes unrestricted.

The null makes no reference to the graph. The choice of neighbors affects which spillovers the test has power to detect, and rejection alone cannot identify the route of influence. The graph also affects calibration. When a few units determine many exposures, the approximation can fail even in a large experiment (Section~\ref{sec:accuracy}).

\subsection{A score computed from the controls}
Before assignment, divide the units into \(G\) strata. For example, take one stratum per distinct degree. Given only that a unit is a control, its exposure distribution depends on its degree alone. If a pretreatment characteristic such as region predicts outcomes, consider subdividing degree groups by that characteristic. Simulating assignments on the fixed graph can show how often each proposed subgroup would contain at least two controls with different exposures. If some degrees are rare, the corrected tests in Sections~\ref{sec:direct} and~\ref{sec:accuracy} also allow pooling degrees in advance.

Suppose stratum \(g\) contains \(n_g\) units, of whom \(m_g\) become controls. Among those controls, let \(\bar Y_{C,g}\) and \(\bar E_{C,g}\) denote the mean outcome and mean exposure. For a control \(i\) in stratum \(g(i)\), write \(x_i=E_i-\bar E_{C,g(i)}\) and \(w_i=Y_i-\bar Y_{C,g(i)}\). With a separate intercept for each stratum, the fitted exposure slope and its score are
\begin{equation}
 \widehat\beta=\frac{S}{\sum_{i:C_i=1}x_i^2},
 \qquad S=\sum_{i:C_i=1} x_iw_i .
 \label{eq:score}
\end{equation}
For a designated set of focal units, \citet{athey} take the covariance between outcome residuals and the fraction of treated neighbors. \citet{alzubaidi} evaluate this score in nearest-neighbor experiments. Our score uses all observed controls. The same assignment selects them and determines their exposures. A stratum with zero or one control contributes zero. We set empty sums and averages to zero.

Write \(Q_{Eg}=\sum_{i\in g:C_i=1}x_i^2\), \(Q_{Yg}=\sum_{i\in g:C_i=1}w_i^2\), and \(Q_E=\sum_g Q_{Eg}\), where \(i\in g\) means \(g(i)=g\). Set \(x_i=w_i=0\) off the control set. Because the \(w_i\)'s sum to zero within strata, \(S=\sum_i C_iw_i(E_i-p)\). When \(Q_E>0\), \(0.1\widehat\beta\) describes the fitted difference in outcomes for a ten-percentage-point increase in exposure within a stratum.

Equation~\eqref{eq:controlnull} concerns individual outcomes across assignments. The slope summarizes just one pattern the data might reveal. Suppose treating one particular unit adds the same amount to every control's outcome. This violates the null, yet centering within strata removes the entire shift. On every assignment, \(S\) is identical to the score we would have obtained without that spillover.

\subsection{Two reference distributions}
When \(Q_E>0\), the fitted regression assigns control \(i\) the residual \(w_i-\widehat\beta x_i\). The individual robust standard error of the slope (HC0, \citep{white}) is \(\sqrt{\widehat V_{\rm HC0}}/Q_E\), where
\[
 \widehat V_{\rm HC0}=\sum_{i:C_i=1}x_i^2(w_i-\widehat\beta x_i)^2 .
\]

Thus dividing the slope by its standard error gives \(S/\sqrt{\widehat V_{\rm HC0}}\). We compare this ratio with a standard normal variable.

A second approach holds the observed control outcomes fixed and randomly permutes the exposures among controls in each stratum. We call this the \emph{ordinary exposure shuffle}. Choose each permutation uniformly and independently across strata. The resulting score is \(S^\pi=\sum_{i:C_i=1}w_i x_{\pi(i)}\). Since \(Q_E\) stays fixed, score and slope rank permutations identically whenever the slope exists. Given only that a degree-\(d\) unit is a control, its exposure has law \(\mathrm{Binomial}(d,p)/d\). Shared assignments can break the symmetry of the joint law \citep{aronowsamii}.

In group formation experiments, \citet{bassegroup} show why some exposure permutations are impossible under the design and when stratified permutations give exact tests. \href{https://arxiv.org/pdf/2403.16673v4\#page=23}{Tiwari and Basu (2026, preprint, Example~3)} relabel vertices within degree and treatment status. Each new label inherits the old label's exposure since neighbors retain their treatment status. Uniform relabeling therefore shuffles control exposures within degree. Their validity result varies the graph given assignment. We study rejection under repeated assignments on a fixed graph.

Prespecify an upper, lower, or two-sided test. Write \(L(t)=t,-t,\) or \(|t|\), respectively. Using all permutations with their conditional probabilities gives the \emph{full} shuffle \(p\)-value \(\mathbb P_\pi\{L(S^\pi)\ge L(S)\}\), including ties. A normal test with statistic \(T\) uses \(\mathbb P\{L(N)\ge L(T)\}\) for \(N\sim N(0,1)\). Reject when the chosen \(p\)-value is at most the prespecified \(0<\alpha<1\).

If the HC0 standard error is zero, we report a \(p\)-value of one. We use the same convention for HC0 when \(Q_E=0\), since the slope is then undefined. In that case \(S=0\) and every shuffled score is zero, so the ordinary shuffle also gives a \(p\)-value of one.

\section{How the two tests miss the same dependence}\label{sec:calibration}
Under repeated assignment, the controls change and their exposures change with them. A shuffle keeps the controls fixed and rearranges their exposures. To see what this difference costs, we first calculate which pairs of units contribute to the variance under assignment.

\subsection{The missing covariance terms}\label{sec:variancecomparison}
Imagine repeating the assignment under the null. The mean among controls changes, but the stratum mean of all baselines, \(\bar y_g=n_g^{-1}\sum_{i:g(i)=g}y_i\), stays fixed. Set \(u_i=y_i-\bar y_{g(i)}\). First replace the fitted means in the score by these fixed means, giving \(S_0=\sum_i C_i u_i(E_i-p)\). Subtracting the observed score and collecting terms within each stratum gives
\[
 S_0-S=\sum_{g:\,m_g>0}m_g
 (\bar Y_{C,g}-\bar y_g)(\bar E_{C,g}-p).
\]
This identity isolates the effect of fitting the means. Section~\ref{supp:centering} bounds the expression on the right. For now the advantage of \(S_0\) is that its weights \(u_i\) stay fixed across assignments.

Let \(A\) be the adjacency matrix, \(D=\operatorname{diag}(d_i)\), \(W=D^{-1}A\), \(v=pq\), and \(\xi_i=Z_i-p\). Then \(E_i-p=(W\xi)_i\). To calculate the covariance matrix \(K\) of the vector with entries \(C_i(E_i-p)\), take any fixed vector \(f\) and put \(b=D^{-1}f\). Substituting \(C_i=q-\xi_i\) and combining the two orientations of each edge gives
\begin{equation}\label{eq:orthog}
 \sum_i C_i f_i(E_i-p)=q\sum_j(Ab)_j\xi_j
 -\sum_{i<j:\,A_{ij}=1}(b_i+b_j)\xi_i\xi_j .
\end{equation}
The terms have mean zero. In the product of any two different monomials, at least one centered coin occurs just once, independently of the remaining factors. Thus all cross terms vanish in expectation. The linear and quadratic monomials have variances \(v\) and \(v^2\), respectively, and the sum of \((b_i+b_j)^2\) over edges equals \(b^\top(D+A)b\). The variance is therefore \(q^2v\|Ab\|^2+v^2 b^\top(D+A)b\). This quadratic form identifies \(K\). At \(f=u\), write \(V_D\) for the full variance and \(V_P\) for its diagonal part. Then
\begin{align}
 K &= D^{-1}\{q^2v A^2+v^2(D+A)\}D^{-1},\notag\\
 V_D &= u^\top K u,\qquad V_P=qv\sum_i u_i^2/d_i .
 \label{eq:variances}
\end{align}

Thus \(V_D=\operatorname{Var}_{\mathbf{Z}}(S_0)\) uses fixed centering, whereas \(V_{\rm fit}=\operatorname{Var}_{\mathbf{Z}}(S)\) refits the means at each assignment. We will show when their ratio approaches one. The diagonal part \(V_P\) is the first-order target of HC0 and the ordinary within-degree shuffle.

When there is some within-stratum baseline variation, write \(R_n=V_D/V_P\). Since \((A^2)_{ii}=d_i\), the diagonal entries of \(K\) are \((q^2v+v^2)/d_i=qv/d_i\). For \(i\ne j\), \((A^2)_{ij}\) counts the common neighbors of \(i\) and \(j\). Expanding \(u^\top K u\) gives
\begin{equation}
 R_n=1+
 \frac{\displaystyle\sum_{i\ne j}
    \frac{u_i u_j}{d_i d_j}
    \{p A_{ij}+q |N(i)\cap N(j)|\}}
      {\displaystyle\sum_i u_i^2/d_i}.
 \label{eq:distortion}
\end{equation}
The sum counts each unordered pair twice. Adjacent units share a dependence because \(Z_i\) determines both whether \(i\)'s outcome enters and how much \(i\) contributes to \(j\)'s exposure. For units sharing a neighbor \(k\), both exposures contain \(Z_k\). Each weight in braces is positive for such pairs. Baselines on the same side of their stratum means increase the variance relative to shuffling. Opposite deviations reduce it. A related dependence occurs when several regions share an industry shock in shift-share regressions \citep{adao}.

The fixed-mean calculation also follows from work on indirect effects. Apply the estimator of \citet{huliwager} (\href{https://arxiv.org/pdf/2104.03802v4\#page=9}{preprint, eq.~(A3)}, with \(j\) the sender) to \(X_i(\mathbf{z})=(1-z_i)u_i/d_i\). Since \(Z_j/p-(1-Z_j)/q=\xi_j/v\), it gives
\[
 \frac{1}{n}\sum_{i,j} A_{ij}X_i(\mathbf{Z})
 \left(\frac{Z_j}{p}-\frac{1-Z_j}{q}\right)=\frac{S_0}{nv}.
\]
This transformed outcome has intercept \(u_i/d_i\), own-treatment effect \(-u_i/d_i\), and zero peer effects. \citet{luliliu} study the indirect-effect estimator under bounded neighborhood interference. Multiplying the variance in \href{https://arxiv.org/pdf/2408.17205v1\#page=11}{Proposition~3 of their 2024 preprint} by \((nv)^2\) gives \(V_D\). \citet{liwager} study indirect effects on random graphs.

\subsection{What an exposure shuffle measures}
For one assignment, write \(\widehat V_P\) for the conditional variance of \(S^\pi\). In a stratum with \(m=m_g\ge2\) controls, every permuted exposure deviation has mean zero and variance \(Q_{Eg}/m\). Since their sum is fixed at zero and the off-diagonal covariances are equal, each such covariance is \(-Q_{Eg}/[m(m-1)]\). Also \(\sum_{i\ne j} w_iw_j=-Q_{Yg}\) within the stratum. Multiplying and summing, then using independence across strata, yields
\begin{equation}\label{eq:shufflevariance}
 \mathbb E_\pi S^\pi=0,\qquad
 \widehat V_P=\operatorname{Var}_\pi(S^\pi)=
 \sum_{g:m_g\ge2}\frac{Q_{Yg}Q_{Eg}}{m_g-1}.
\end{equation}
Before observing other assignments, a degree-\(d\) control has exposure variance \(v/d\). Multiplying by the control probability \(q\) explains the weight \(qv/d\) in \(V_P\). Section~\ref{sec:shuffleproof} accounts for control selection in proving concentration of both \(\widehat V_P\) and HC0 around this target for equal-degree strata. Permutation and sampling variances can differ even for independent observation pairs \citep{diciccio}. For time series, \citet{romanotirlea} adjust regression permutation tests for serial dependence. Here the design identifies the missing cross-products.

\subsection{How often do the two tests reject?}
The accuracy of the comparison depends on how widely the within-stratum variation is distributed across people. Let $M_u=\max_i|u_i|$. When $M_u>0$, define
\begin{equation}
 H=\frac{\sum_i u_i^2}{M_u^2} .\label{eq:effective}
\end{equation}
The largest share of total within-stratum variation contributed by any one unit is $1/H$. With a single stratum and $k$ ones among $n$ binary outcomes, $0<k\le n/2$, we have $H=k/(1-k/n)$. Balanced outcomes give $H=n$, while six ones among hundreds of zeros give $H$ close to six. If $M_u=0$, the score vanishes on every assignment and we do not reject.

Set $a=1$ for a one-sided test and $a=2$ for a two-sided test, with the tail chosen before assignment. Write $\Phi$ for the standard normal distribution function, $z_t=\Phi^{-1}(t)$ and
\[
 F_a(\alpha,r)=a\Phi(z_{\alpha/a}/\sqrt r),\qquad 0<\alpha<1 .
\]
This is the rejection probability for an \(N(0,r)\) statistic at standard normal cutoffs. We use the actual graph's ratio, which need not converge. Write \(\mathbb P_{\mathbf{Z}}\) for probability over assignments, keeping the graph and baseline outcomes fixed.

\begin{theorem}[HC0 and the ordinary shuffle]\label{thm:calibration}
Under \eqref{eq:controlnull}, let the graph be fixed, simple, and undirected, with \(1\le d_i\le d_{\max}\), independent Bernoulli assignments of common probability \(0<p<1\), and \(G\) prespecified nonempty strata, each containing units of one degree. Suppose \(M_u>0\). For either the HC0 or the full ordinary shuffle \(p\)-value \(P\), in any prespecified tail,
\begin{equation}\label{eq:ordinaryrate}
 \sup_{0<\alpha<1}
 \left|\mathbb P_{\mathbf{Z}}(P\le\alpha)-F_a(\alpha,R_n)\right|
 \le C(p,d_{\max},G)/\sqrt H .
\end{equation}
For the same tail and level, the probability that HC0 and the full ordinary shuffle give different decisions on the same assignment is also at most \(C(p,d_{\max},G)/\sqrt H\), uniformly in the level.
\end{theorem}

When \(\alpha/a<1/2\), \(R_n>1\) moves the negative quantile toward zero, increasing rejection above \(\alpha\) to first order. A ratio below one has the opposite effect. The agreement of the two decisions is a stronger conclusion than agreement of their rejection rates. Two tests could each reject on 5\% of assignments and never reject together.

Two comparisons separate the effect of estimating the means and variance from the effect of using a permutation reference. We state them here for HC0 and the ordinary shuffle and give their proofs in Sections~\ref{supp:normal}--\ref{supp:consequences}. Write \(\mathcal A\triangle\mathcal B\) for the event that exactly one of \(\mathcal A,\mathcal B\) occurs.

Under the assumptions of Theorem~\ref{thm:calibration}, take \(\widehat M=\widehat V_{\rm HC0}\) or \(\widehat V_P\), both with target \(M=V_P\). Set \(T_M^\circ=S_0/\sqrt M\) and \(T_M=S/\sqrt{\widehat M}\), assigning \(T_M=0\) when the estimate is zero and taking \(\widehat V_{\rm HC0}=0\) if \(Q_E=0\). Below, \(\varepsilon=C(p,d_{\max},G)/\sqrt H\).

\begin{lemma}[Fitting the statistic]\label{lem:fit-main}
For either of these nonnegative estimates, \(\mathbb P_{\mathbf{Z}}(\widehat M=0)\le\varepsilon^2\). Uniformly over real \(x\),
\[
 \left|\mathbb P_{\mathbf{Z}}(T_M^\circ\le x)-\Phi(x\sqrt{M/V_D})\right|\le\varepsilon,
 \qquad
 \mathbb P_{\mathbf{Z}}\big(\{T_M\ge x\}\triangle\{T_M^\circ\ge x\}\big)\le\varepsilon .
\]
Both bounds also hold with strict inequalities inside the events, using \(<\) and \(>\), respectively.
\end{lemma}

The second bound controls crossings of a cutoff on the same assignment. In \eqref{eq:orthog}, conditioning on assignments outside a set of nonadjacent vertices makes \(S_0\) linear in the remaining independent assignments. Section~\ref{supp:normal} uses this fact and bounds on the change from redrawing one assignment to control crossings even when the denominator depends on those assignments.

\begin{lemma}[Changing the reference]\label{lem:ref-main}
For the full ordinary shuffle with \(\widehat M=\widehat V_P\), put \(z=z_{1-\alpha/a}\). Uniformly over \(0<\alpha<1\),
\[
 \mathbb P_{\mathbf{Z}}\big(\{P\le\alpha\}\triangle\{L(T_M)\ge z\}\big)\le\varepsilon .
\]
\end{lemma}

Section~\ref{supp:tails} brackets the inclusive shuffle tails. Relative errors in the extreme tails matter because the derivative of \(F_a(\alpha,R_n)\) can be unbounded near zero.

\begin{proof}[Proof of Theorem~\ref{thm:calibration}]
Put \(z=z_{1-\alpha/a}\). With positive variance HC0 rejects precisely when \(L(T_M)\ge z\). A zero estimate costs at most \(\varepsilon^2\), and Lemma~\ref{lem:ref-main} handles the shuffle. By Lemma~\ref{lem:fit-main}, replacing \(T_M\) by \(T_M^\circ\) changes either signed decision with probability at most \(\varepsilon\). For a lower tail take complements of the strict comparisons at \(-z\). For two sides take the union of both tails, at cost at most \(2\varepsilon\).

Each decision thus differs from the common event \(L(T_M^\circ)\ge z\) with probability \(O(\varepsilon)\), giving the disagreement bound by a union bound. By Lemma~\ref{lem:fit-main}, each signed tail of this common statistic has probability \(\Phi(-z\sqrt{M/V_D})+O(\varepsilon)\). For two sides \(z>0\) so the tails are disjoint. Since \(-z=z_{\alpha/a}\) and \(V_D/M=R_n\), this proves \eqref{eq:ordinaryrate}.
\end{proof}

\subsection{The same outcomes in two arrangements}\label{sec:cycles}
\begin{figure}[!htbp]
\centering
\includegraphics[width=.86\linewidth]{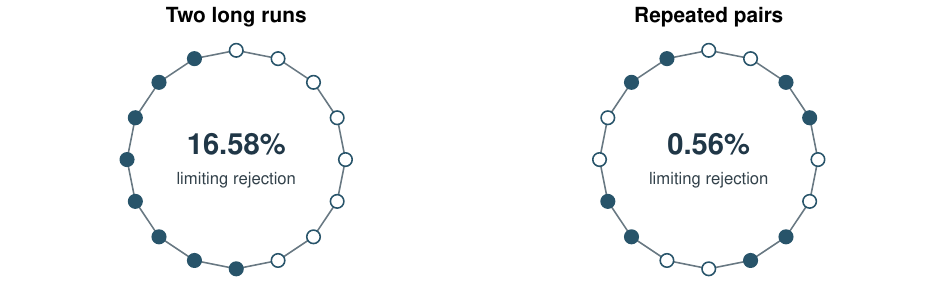}
\caption{Two arrangements of the same outcomes on a ring. Filled vertices have outcome one and open vertices zero. Each drawing shows 16 vertices. The percentages are the limiting rejection rates of HC0 and the full ordinary shuffle as the rings grow, for a two-sided 5\% test under the null.}\label{fig:cycle}
\end{figure}

Consider a ring of even size with one stratum, no treatment effects, and fair assignments. Half the outcomes are zero and half are one. In both arrangements in Figure~\ref{fig:cycle}, \(u_i=\pm1/2\), \(\|u\|^2=n/4\), and \(H=n\). Every vertex has degree two, so \eqref{eq:variances} gives
\[
 R_n=\frac{\|Au\|^2}{4\|u\|^2}
       +\frac12\left(1+\frac{u^\top Au}{2\|u\|^2}\right).
\]
Place the zeros on one consecutive half of the ring and the ones on the other. Except at the four vertices touching the boundaries, \(Au=2u\) coordinatewise. Hence \(R_n\to2\). Instead, repeat \(0,0,1,1\) around a ring whose size is a multiple of four. Every vertex now has one neighbor of each kind, so \(Au=0\) and \(R_n=1/2\) for every such \(n\). Theorem~\ref{thm:calibration} gives the two limiting rejection rates in the figure. Increasing the number of vertices does not resolve either error.

\section{A correction using all observed controls}\label{sec:direct}
The two arrangements on the ring call for opposite adjustments. In the first we need to widen the reference distribution and in the second we need to narrow it. To determine the adjustment from one experiment, we estimate the full variance in \eqref{eq:variances} from the pairs of outcomes we observe.

\subsection{Estimating the variance under assignment}\label{sec:correction}
Each term of \(u^\top K u\) is a square or a cross-product multiplied by a known weight. If we knew the population means, we could observe a square whenever that person was a control, with probability \(q\). A cross-product requires two controls, with probability \(q^2\). Dividing each observed term by its observation probability therefore recovers the full variance in expectation \citep{harshawvariance}.

We substitute the fitted means. With \(r_i=w_i/q\) on controls and zero elsewhere, the \emph{direct} estimator is
\begin{equation}
 \widehat V_D=r^\top K r-p\sum_i K_{ii}r_i^2,\qquad K_{ii}=qv/d_i .
 \label{eq:estimatedvar}
\end{equation}
The subtraction changes the weight on squares from \(1/q^2\) to \(1/q\). Fitting means can introduce bias. Although the variance is nonnegative, its estimate can be negative if the negative cross-products outweigh the other terms. Whenever a test requires a variance estimate that is zero or negative, we report a \(p\)-value of one.

For computation, now take \(f_i=w_i/d_i\) and put \(X_c=f^\top Df\) and \(U=\|Af\|^2\). Substituting \(D^{-1}r=f/q\) cancels the diagonal adjustment and gives
\begin{equation}\label{eq:fast}
 \widehat V_D=vU+p^2 f^\top Af .
\end{equation}
Compute the neighbor totals \(Af\) at every vertex. A treated vertex has \(f_i=0\) but can have a nonzero neighbor total.

An alternative is to sum observed score products within graph distance two \citep{leung,gaoding}. Define \(\psi_i=C_iw_i(E_i-p)\) and
\[
 \widehat V_2=\sum_{i,j:\,\operatorname{dist}(i,j)\le2}\psi_i\psi_j,
\]
including squares and both orders of each distinct pair. The distance-two test compares \(S/\sqrt{\widehat V_2}\) with a standard normal variable, using the same rule for nonpositive estimates. It uses the realized exposure products. The direct estimate instead averages each product's assignment weight given the two endpoint assignments, as in \href{https://arxiv.org/pdf/2309.03969v3\#page=5}{Choi (2024, preprint, eq.~4)}. Indeed, put \(a_i=C_i(E_i-p)\) and \(\pi_{ij}=\mathbb E_{\mathbf{Z}}(C_iC_j)\). Since \(a_i a_j\) vanishes unless both units are controls,
\[
 \mathbb E_{\mathbf{Z}}(a_i a_j\mid Z_i,Z_j)=C_iC_jK_{ij}/\pi_{ij}.
\]
Multiplying by \(u_i u_j\) and summing gives the known-mean version of \eqref{eq:estimatedvar}. With fitted means we use \(w_iw_j\), which can depend on the other assignments. Thus this identity alone cannot rank the two estimators by precision. Section~\ref{sec:compare} compares the resulting tests.

\subsection{Two ways to use the correction}\label{sec:twotests}
For the \emph{analytical test}, divide \(S\) by \(\sqrt{\widehat V_D}\) and use a standard normal reference. When \(Q_E>0\) and \(\widehat V_D>0\), this is equivalent to using \(\sqrt{\widehat V_D}/Q_E\) as the standard error of the fitted slope. We calibrate this standard error under the null. Its use in a confidence interval for a causal effect under spillovers would require additional justification.

For the \emph{rescaled shuffle}, multiply each permuted score \(S^\pi\) by \(\sqrt{\widehat V_D/\widehat V_P}\), giving variance \(\widehat V_D\). Equivalently, the full rescaled shuffle reports
\[
 P=\mathbb P_\pi\!\left\{L\big(S^\pi/\sqrt{\widehat V_P}\big)
                       \ge L\big(S/\sqrt{\widehat V_D}\big)\right\}.
\]
Prespecify the reference and tail. The rescaled shuffle requires two positive variance estimates and can be inexact even with full enumeration. If \(Q_E=0\) and \(\widehat V_D>0\), the analytical statistic is zero, giving a \(p\)-value of \(1/2\) for either signed tail and one for two sides.

For any test with \(p\)-value \(P\), define the calibration error under the null as the supremum of the absolute gap between the actual and nominal rejection probabilities,
\[
 \operatorname{err}(P):=\sup_{0<\alpha<1}
 \left|\mathbb P_{\mathbf{Z}}(P\le\alpha)-\alpha\right|.
\]
\begin{theorem}[Calibration at fixed treatment probability]\label{thm:student}
Assume the conditions of Theorem~\ref{thm:calibration}, allowing mixed degrees within strata. For any prespecified tail, the analytical and full rescaled shuffle tests with \(\widehat V_D\) and the distance-two analytical test each satisfy
\begin{equation}\label{eq:directrate}
 \operatorname{err}(P)\le \frac{C(p,d_{\max},G)}{\sqrt H}.
\end{equation}
\end{theorem}

\begin{proof}
Sections~\ref{supp:fixed}, \ref{supp:normal}, and \ref{supp:tails} extend Lemmas~\ref{lem:fit-main} and~\ref{lem:ref-main} to \(\widehat M=\widehat V_D\), \(M=V_D\), and the full rescaled shuffle. Here we set \(T_M=0\) on \(\{\widehat M\le0\}\), whose probability is at most \(\varepsilon^2\). Mixed degrees are allowed because the standardized permutation reference uses its own variance \(\widehat V_P\), which need not estimate \(M\). The argument of Theorem~\ref{thm:calibration} now gives \(F_a(\alpha,1)=\alpha\) up to \(O(H^{-1/2})\). For the distance-two analytical test, Sections~\ref{supp:fixed} and \ref{supp:normal} give Lemma~\ref{lem:fit-main} with \(\widehat M=\widehat V_2\), so the same conclusion holds.
\end{proof}

For fixed \(p,G\), bounded degrees, and \(H\to\infty\), both corrected tests attain their nominal level (5\% in both arrangements in Figure~\ref{fig:cycle}). Then \(\widehat V_D/V_D\to1\) in probability and the deterministic ratio \(\operatorname{Var}_{\mathbf{Z}}(S)/V_D\) tends to one. Mixing degrees can change the ordinary shuffle variance and its agreement with HC0 (Section~\ref{supp:consequences}).

A full rescaled two-sided \(p\)-value can even be zero under the null. Take three disjoint pairs with baselines \((+1,-1)\) in one stratum under fair assignment. Suppose both members of one pair and only the positive member of each other pair are controls. Every shuffle selects two of the centered outcomes \(1/2,-3/2,1/2,1/2\) for exposure one. Thus \(|S^\pi|=|S|=1\), but \eqref{eq:fast} gives \(\widehat V_D=3/8\). Rescaling shrinks every absolute shuffled score to \(\sqrt{3/8}\) (Section~\ref{supp:mc}).

Draw \(B\) permutations independently and uniformly with replacement. Report \((1+J)/(B+1)\) \citep{phipson}, where \(J\) counts rescaled scores at least as extreme as observed. Retain the invalid-variance rule. Over assignments and draws, \eqref{eq:directrate} bounds the error relative to \(\lfloor(B+1)\alpha\rfloor/(B+1)\), still 5\% at level 5\% with 999 draws (Section~\ref{supp:mc}).

\subsection{Power against an exposure effect}\label{sec:power}
Suppose an untreated unit's outcome is \(y_i+h(W\mathbf{z})_i/\sqrt n\). Moving from no treated neighbors to all neighbors treated changes the outcome by \(h/\sqrt n\). Centering adds \(hx_i/\sqrt n\) to \(w_i\), shifting the score by \(hQ_E/\sqrt n\). Since \(Q_E/n\) converges in probability to a positive constant under the assumptions below, fixing \(h\) keeps this shift on the scale of the null standard deviation, of order \(\sqrt n\).

\begin{proposition}[Local power]\label{prop:local}
Under the independent assignments of Section~\ref{sec:theory}, fix $p$ and $G$. Assume prespecified equal-degree strata, bounded $d_{\max}$, and uniformly bounded baselines with $\liminf_n n^{-1}\sum_i u_i^2>0$. Suppose \(V_D/n\to s^2>0\), and \(n^{-1}\sum_i d_i^{-1}\to\ell\). Under the stated exposure model, let \(\widehat V\) be either the direct estimate \(\widehat V_D\) or the normalized estimate \(\widehat V_N\) defined in \eqref{eq:normalized}. Then
\[
 S/\sqrt{\widehat V}\ \Longrightarrow\ N(hqv\ell/s,1).
\]
For this limit take the ratio to be zero if \(\widehat V\le0\). For any fixed tail and level \(0<\alpha<1\), the analytical test and the full rescaled shuffle have the same limiting power. For a two-sided test, putting \(\delta=hqv\ell/s\), this power is \(\Phi(z_{\alpha/2}-\delta)+\Phi(z_{\alpha/2}+\delta)\). A \(d\)-regular graph gives \(\ell=1/d\).
\end{proposition}

The effect shifts \(S/\sqrt n\) by \(hQ_E/n\to hqv\ell\) in probability. For the same permutation under both schedules, the shift in \(S^\pi/\sqrt n\) is \(h\sum_{i:C_i=1}x_ix_{\pi(i)}/n\). This shift vanishes in probability since its conditional mean is zero and its variance is at most \(2h^2/n\) by \eqref{eq:shufflevariance} and \(Q_{Eg}\le m_g\). Section~\ref{supp:power} also shows that \(\widehat V/n\to s^2\) in probability for either estimator under both schedules.

On the ring in Figure~\ref{fig:cycle}, the baselines are binary and the additive effect gives real-valued outcomes. With fair assignments, degree two, and \(u_i^2=1/4\), we have \(V_P/n=1/64\) and \(qv\ell=1/16\). Thus \(R_n\to R\) gives \(s^2=R/64\) and \(\delta=h/(2\sqrt R)\). The two arrangements have the same limiting shift in \(S/\sqrt n\), but its limiting standard deviation is twice as large for two long runs (\(R=2\)) as for repeated pairs (\(R=1/2\)). This explains the power difference in Table~\ref{tab:ringpower}.

\begin{table}[!htbp]\centering
\caption{Limiting rejection percentages at a two-sided 5\% level on the ring in Figure~\ref{fig:cycle}. Proposition~\ref{prop:local} gives the same values for the analytical test and full rescaled shuffle with either estimator. The null corresponds to \(h=0\).}\label{tab:ringpower}
\setlength{\tabcolsep}{10pt}
\begin{tabular}{@{}lrrrr@{}}\toprule
Arrangement & \(h=0\) & \(h=2\) & \(h=4\) & \(h=6\)\\\midrule
Two long runs & 5.0 & 10.9 & 29.3 & 56.4\\
Repeated pairs & 5.0 & 29.3 & 80.7 & 98.9\\\bottomrule
\end{tabular}
\end{table}

\href{https://arxiv.org/pdf/2605.09726v2\#page=12}{Gao et al. (2026, preprint, Theorem~4.2)} give a consistent test for linear exposure effects common to both arms under degree and outcome restrictions and a mean squared slope bounded away from zero. Here only untreated outcomes have a specified slope, which shrinks with \(n\).

\section{When is the approximation accurate?}\label{sec:accuracy}
How large must a network be for the corrected test to be reliable? Theorem~\ref{thm:student} suggests looking first at how much of the variation comes from a single person. When \(H=n\), the bound in Theorem~\ref{thm:student} decreases as \(n^{-1/2}\) for fixed \(p,G\) and bounded degrees. This order cannot be improved in general. Consider disjoint pairs with baselines \((0,1)\) on each pair and independent fair assignments. For both direct tests, rounding a cutoff to an attainable score leaves an error of this order along a subsequence at any fixed level (Theorem~\ref{supp:sharp-fixed}).

A large \(H\) cannot compensate for a few influential hubs. In particular, the bounded-degree guarantee does not cover sequences of heavy-tailed networks whose maximum degree grows without bound. Take four disjoint stars, each with \(m\) leaves. Set all baselines in the first two stars to one and all others to zero. Then \(H=n=4(m+1)\). Use independent fair assignments and separate strata for centers and leaves. The four centers' treatment indicators \(Z_1,\ldots,Z_4\) determine every leaf's exposure.

Let \(L_j\) sum the centered outcomes of control leaves in star \(j\). Each star has \(m/2+o_{\mathbb P}(m)\) control leaves, so their pooled mean converges in probability to \(1/2\). Thus \(L_j/m\to s_j/4\) in probability for \(s=(1,1,-1,-1)\). Since \(\sum_j L_j=0\) and the four centers add only \(O(1)\) to the score, \(S=\sum_j Z_jL_j+O(1)\). In \eqref{eq:fast}, \(Af\) equals \(L_j\) at center \(j\) and has magnitude at most \(1/m\) at each leaf. Thus each of the \(4m\) edges contributes at most \(2/m\) in absolute value to \(f^\top Af\), giving
\[
 \frac{\widehat V_D}{m^2}=\frac14\sum_{j=1}^4 (L_j/m)^2+o(1)
 \ \xrightarrow{\mathbb P}\ \frac1{16}.
\]
In fact, \(\widehat V_D/V_D\to1\) in probability. To see this, put \(b=D^{-1}u\). Then \(\|Ab\|^2=m^2+1/m\), \(b^\top Db=m+1/m\), and \(b^\top Ab=2\), so \eqref{eq:variances} gives \(V_D=(m^2+m+2+2/m)/16\). The failure is in the normal approximation. The direct statistic converges in distribution to \(Z_1+Z_2-Z_3-Z_4\). Only the two atoms at \(\pm2\) exceed the two-sided 5\% cutoff of about \(1.96\) in absolute value. Each has mass \(1/16\), giving a limiting rejection rate of \(12.5\%\).

The bound gives no universal minimum sample size. Only controls reveal their baselines. If a known \(B_y>0\) bounds the baseline range within every stratum, then \(M_u\le B_y\). Restricting to controls and recentering at their means can only decrease the sum of squares, so \(H\ge\sum_g Q_{Yg}/B_y^2\) when \(M_u>0\). For binary outcomes take \(B_y=1\).

\subsection{Why scarce controls can make the correction unstable}\label{sec:normalization}
Theorem~\ref{thm:student} allows any fixed treatment probability, but its constant can depend on that probability. We observe the baseline product for an edge only when both endpoints are controls. When treatment is common, a few such edges can have a large influence on the correction.

For a concrete example, take \(r\) disjoint pairs. Then \(U=X_c\) because the adjacency matrix simply interchanges partners. Give each pair baselines \(+1,-1\) and use one stratum. Let \(K_c\) count controls, \(h_c\) count pairs with two controls, and \(\mu\) be the control mean (zero if \(K_c=0\)). Then \(X_c=K_c(1-\mu^2)\). Each pair of controls contributes \(-2(1-\mu^2)\) to \(f^\top Af\). It follows that
\[
 \widehat V_D=p(qK_c-2ph_c)(1-\mu^2),\qquad V_D=2rpq^3 .
\]
For the second identity, the quadratic terms in \eqref{eq:orthog} vanish because the endpoint values sum to zero on every edge. The remaining \(2r\) independent terms each have variance \(q^2v\). 

The difference \(qK_c-2ph_c\) has mean \(2rq^3\), whereas its two terms have means \(2rq^2\) and \(2rpq^2\). When \(q\) is small, noise in the count of double controls can overwhelm the difference. We can avoid the subtraction of two noisy counts by estimating how strongly the endpoints are associated, using the same observed edges in the numerator and denominator.

\subsection{Normalizing the contribution of observed edges}\label{sec:normalized}
The key is to separate the scale of the baseline deviations from the association between neighbors. For a general graph put \(b=D^{-1}u\), \(X=b^\top Db\), \(Y=\|Ab\|^2\), and \(B_+=\sum_{i\sim j}(b_i+b_j)^2\), counting each edge once. For \(M_u>0\), the fixed-mean calculation in \eqref{eq:variances} can be written as
\[
 t=\frac{b^\top Ab}{X}=\frac{B_+}{X}-1,\qquad
 V_D=q^2vY+v^2X(1+t).
\]
Thus \(t\) is the correlation of the two endpoint values of \(b\) on a uniformly chosen, randomly oriented edge, a measure of assortativity \citep{newman}. Each endpoint has mean zero since \(\sum_i d_i b_i=\sum_i u_i=0\). The product moment and second moment are \(b^\top A b\) and \(X\), respectively, each divided by \(\sum_i d_i\). The ratio \(t\) belongs to \([-1,1]\) since \(2|b_ib_j|\le b_i^2+b_j^2\). Cauchy--Schwarz gives \(X^2t^2=(b^\top Ab)^2\le\|b\|^2Y\le XY\), so \(Y\ge Xt^2\).

Estimate \(t\) using only edges with two controls. With \(\mathcal C=\{\{i,j\}:i\sim j,\ C_iC_j=1\}\), set
\begin{equation}\label{eq:ratio}
 T=\sum_{\{i,j\}\in\mathcal C}(f_i^2+f_j^2),\quad
 W_c=\sum_{\{i,j\}\in\mathcal C}(f_i+f_j)^2,\quad
 \rho=\begin{cases}W_c/T-1,&T>0,\\0,&T=0.\end{cases}
\end{equation}
Here \(W_c-T=f^\top Af\) is the cross-product in \eqref{eq:fast}. Using the same edges in both sums keeps \(|\rho|\le1\), even though the mean on these edges need not vanish. If \(T=0\), no control with \(w_i\ne0\) has a control neighbor. All such controls have exposure one, so \(S=0\) by centering.

To check the weights, temporarily replace \(f_i\) by \(C_i u_i/d_i\). Each edge has two controls with probability \(q^2\), so \(T,W_c\) have expectations \(q^2X,q^2B_+\). Also \(\mathbb E X_c=qX\) and \(\mathbb E U=qX+q^2(Y-X)\). Indeed the squares in \(U\) sum to \(X_c\), and every cross-product requires two controls. Thus \(U-pX_c\) estimates \(q^2Y\). Since \(Y\ge Xt^2\), we impose the corresponding lower bound \(qX_c\rho^2\) and use \(pX_c(1+\rho)\) to estimate \(pqX(1+t)\). Returning to the fitted deviations and multiplying the sum by \(v\) gives the \emph{normalized} estimator
\begin{equation}\label{eq:normalized}
 \widehat V_N=v\left[\max\{U-pX_c,\ qX_c\rho^2\}
                         +pX_c(1+\rho)\right].
\end{equation}
If \(\rho\le-1/2\), the lower constraint contributes at least \(qX_c/4\) inside the brackets. Otherwise the last term contributes at least \(pX_c/2\). Thus \(\widehat V_N>0\) whenever \(X_c>0\). This nonlinear estimator can be biased even with known means. Both formulas require only linearly many arithmetic operations in the number of vertices and edges.

On disjoint pairs, \(U-pX_c=qX_c\ge qX_c\rho^2\), so \(\widehat V_N=vX_c(1+p\rho)\). For opposing baselines and at least one pair of controls, \(\rho=-(1-\mu^2)/(1+\mu^2)\), regardless of how many pairs supply the ratio. This removes the unstable subtraction in the direct estimate. With 300 opposing pairs and \(p=3/4\), the two-sided 5\% analytical test rejects on 9.97\% of assignments with the direct estimate and 4.37\% with normalization (Section~\ref{supp:stability}). The direct estimate is nonpositive on 3.76\% of assignments, which count as nonrejections. Other schedules need not give the same ordering.

\subsection{A guarantee across treatment probabilities}
Measure the assignment variance in units of the largest squared baseline deviation, \(V=V_D/M_u^2\). Unlike \(H\), this quantity reflects the treatment probability and the arrangement of outcomes on the graph.

\begin{theorem}[Uniform calibration]\label{thm:uniform}
Under the assumptions of Theorem~\ref{thm:student}, use \(\widehat V_N\) in place of \(\widehat V_D\) in either the analytical test or the full rescaled shuffle. For every \(0<p<1\) and each prespecified tail,
\begin{equation}\label{eq:correctedrate}
 \operatorname{err}(P)\le C(d_{\max},G)/\sqrt V .
\end{equation}
The same bound holds with \(\widehat V_D\) for \(p\le1/2\).
\end{theorem}

\begin{proof}
A single treatment change can make \(T\) in \eqref{eq:ratio} vanish. To control the ratio without dividing by a random quantity, put \(\tau=q^2X\) and \(\beta_+=q^2 B_+\). Since \(\sqrt{W_c}=\sqrt{1+\rho}\sqrt T\) even at zero, the triangle inequality gives
\[
 \left|\sqrt{(1+\rho)\tau}-\sqrt{\beta_+}\right|
 \le\sqrt2\,|\sqrt T-\sqrt\tau|+|\sqrt{W_c}-\sqrt{\beta_+}|.
\]
Multiplying by the sum of the roots on the left and using \(\beta_+=(1+t)\tau\) controls \(\tau|\rho-t|\) without dividing by \(T\). Section~\ref{supp:roots} uses this inequality to bound the mean squared relative error of \(\widehat V_N\) by \(C(d_{\max},G)/V\) for \(V\ge1\). It also controls how the error bound changes when one assignment is redrawn. For the direct estimate the same argument uses \(p^2\le pq\), which explains the restriction \(p\le1/2\). For any fixed \(0<p_0<1\), the inequality \(p^2\le [p_0/(1-p_0)]pq\) for \(p\le p_0\) gives the same rate with a constant depending also on \(p_0\).

With these bounds Section~\ref{supp:normal} gives Lemma~\ref{lem:fit-main} with \(M=V_D\) and \(\varepsilon=C(d_{\max},G)/\sqrt V\). The tail calculation in Theorem~\ref{thm:calibration} gives analytical rejection probability \(\alpha+O(\varepsilon)\). Section~\ref{supp:tails} bounds the difference between the analytical and full rescaled \(p\)-values by \(\varepsilon\) outside an event of probability \(O(1/V)\). Thus their decisions can differ only on this event or when the analytical \(p\)-value lies in \((\alpha-\varepsilon,\alpha+\varepsilon]\). Its probability is \(O(\varepsilon)\) by the analytical bound at both endpoints, using zero below zero and one at or above one. This proves \eqref{eq:correctedrate} for \(V\ge1\). For \(V<1\) take \(C\ge1\).
\end{proof}

At a fixed treatment probability the new bound recovers the rate in Theorem~\ref{thm:student}. Indeed \(V_D/V_P=qY/X+p(1+t)\ge qt^2+p(1+t)\ge\min(q/4,p/2)\), splitting at \(t=-1/2\). Since \(V_P=qvX\) and \(X\ge M_u^2H/d_{\max}\), this gives
\[
 V\ \ge\ \frac{pq^2}{d_{\max}}\,\min(q/4,p/2)\,H.
\]
An observable lower bound results from replacing \(H\) on the right by \(\sum_g Q_{Yg}/B_y^2\). Before assignment, check the largest degree and simulate how often the proposed strata contain controls with distinct exposures. After assignment, count the strata with variation in both outcomes and exposures and the edges with two controls. A small lower bound is inconclusive. These checks cannot certify accuracy conditional on the observed controls.

The distinction matters when \(p\) varies with the network. The constant in Theorem~\ref{thm:uniform} is independent of \(p\), but a design that supplies little variation can still give a large bound. With bounded degrees and fixed \(G\), \(V\to\infty\) suffices for calibration. The condition need not be necessary.

For example, on the opposing pairs above with \(q\to0\) and \(r\to\infty\), Section~\ref{supp:endpoints} shows that \(\operatorname{err}(P)\to0\) for the two-sided normalized tests exactly when \(rq^2\to\infty\). Here \(rq^2\) is the expected number of pairs with two controls. The direct tests require \(rq^4\to\infty\) on this same sequence. Since \(V=2rpq^3\) here, taking \(r=\lceil q^{-5/2}\rceil\) gives calibrated normalized tests even as \(V\to0\). These thresholds are specific to the opposing pairs.

\subsection{How much does the choice of variance estimate matter?}\label{sec:compare}

We held the graph and the number of ones fixed and changed where the ones fell. On each of two networks with 600 vertices, we set the first 60 baselines to one in either a fixed random ordering of the vertices or a breadth-first traversal. The latter placement clusters the ones. All other baselines were zero. We used one stratum, so \(H=66.7\) to one decimal place throughout. For a given assignment the four tests share the same fitted score and differ only in the variance estimate.

\begin{table}[!htbp]
\centering
\caption{Null rejection percentages for two-sided 5\% normal tests. Each row uses 40,000 assignments shared by the four tests. Monte Carlo standard errors are at most 0.24 percentage points.}\label{tab:methods}
\setlength{\tabcolsep}{5pt}
\begin{tabular}{@{}llcrrrr@{}}
\toprule
Graph & Ones & \(p\) & HC0 & Direct & Normalized & Distance-two\\
\midrule
4-regular & Random & \(1/2\) & 5.47 & 5.02 & 5.00 & 4.76\\
4-regular & Clustered & \(1/2\) & 14.79 & 4.97 & 4.92 & 3.27\\
Cliques of six & Random & \(1/2\) & 5.10 & 5.07 & 5.07 & 4.93\\
Cliques of six & Clustered & \(1/2\) & 32.30 & 5.24 & 5.10 & 8.28\\
\addlinespace[4pt]
4-regular & Clustered & \(7/8\) & 16.49 & 3.04 & 3.20 & 4.97\\
\bottomrule
\end{tabular}
\end{table}

With fair assignments, clustering moved the distance-two test in opposite directions on the two graphs (Table~\ref{tab:methods}). Both design corrections stayed close to 5\%. Raising \(p\) to \(7/8\) on the same clustered 4-regular graph reversed the advantage. The distance-two test was then closest to 5\%, while both corrections were conservative. Here \(V\) fell from \(3.72\) to \(0.36\) with no change in \(H\).

Calibration also affects comparisons of power. We added \(4E_i/\sqrt n\) to each untreated outcome and used separate null simulations to put the tests at comparable rejection rates. On the 4-regular graph with fair assignments, the direct and distance-two tests had powers of 63.3\% and 61.6\% with randomly placed ones, but 43.5\% and 50.5\% with clustered ones. These cutoffs require knowledge of every baseline. Section~\ref{supp:compare} reports power with both cutoff rules and examines smaller samples, additional strata, and nonpositive estimates.

\section{Briefings in Vietnam's National Assembly}\label{sec:vietnam}

Returning to Vietnam's 2019 Labor Code debate, did delegates who received the firms' views speak more or less often in favor of labor interests when more of their provincial colleagues received the citizens' views? We first use the speech records to address this question. We then replay the same experiment with an outcome measured three years before the briefings, so we know that every rejection is a false positive.

\subsection{The briefing assignments and the speeches}

Of the 470 delegates in the analysis of \citet{malesky}, 158 received official National Assembly research. The other 312 were selected with probabilities that varied by province. Within this second group, independent fair coins assigned each delegate a citizen briefing (treatment) or a firm briefing (control). A separate coin determined whether the cover letter emphasized elections or accountability to party leadership. We fix the roster and the letter emphasis. The letter's description of the briefing changes with its content \citep[Fig.~3 and Table~1]{malesky}. We assume the briefing coins remain independent and fair given what we fix. In particular, we assume the logistical exclusion of one intended recipient from the published roster was independent of briefing content \citep[footnote~3]{malesky}.

We link recipients of these two briefings within each province. We condition on the assignments of three recipients without peers and omit them, leaving 309 delegates in 57 provinces. This graph captures one possible route of influence. Caucuses could span provinces, and delegates had broader access to both briefings by caucus time \citep{malesky}.

If \(b\) of the \(d+1\) recipients in a province received the citizen briefing, every control there has exposure \(b/d\). A separate intercept for each province would therefore give \(x_i=0\) for every control, leaving the slope undefined. We use one stratum per distinct degree (\(G=10\)), comparing controls across provinces with the same number of recipients. To account for shared exposure, let \(U_c\) sum the centered control outcomes \(w_i\) in province \(c\), where each recipient has degree \(d_c\). For fair coins, \eqref{eq:fast} gives
\[
 \widehat V_D=\tfrac14 f^\top(A^2+A)f
             =\sum_c\frac{U_c^2}{4d_c}.
\]
Indeed, the provincial block of \(A\) is \(J-I\), where \(J\) is the all-ones matrix of order \(d_c+1\). The corresponding block of \(A^2+A\) is \(d_cJ\), and \(f_i=w_i/d_c\) in that province.

Two coders unaware of the assignments recorded whether each delegate made a pro-labor statement on the floor or in caucus. Silence counts as zero. Under the null, whenever a delegate receives the firm briefing, changing anyone else's briefing leaves that delegate's indicator unchanged. Colleagues might encourage a delegate to speak or leave the delegate feeling that the point had already been made. We therefore use two-sided tests. We chose this analysis retrospectively.

Of the 157 controls, 29 made a pro-labor statement. Eight of the ten degree groups, containing 142 controls, had variation in both speech and exposure. With a separate intercept for each degree, a ten-percentage-point increase in exposure was associated with a decrease of 0.27 percentage points in the frequency of such statements. The corrected standard error under the null was 1.47 percentage points. Using the unrounded standard error and holding it fixed, a two-sided 5\% normal test would require an absolute slope of about 2.89 percentage points per ten-point increase in exposure. This threshold describes the observed test. A power calculation would also have to specify how the outcomes and standard error change under spillovers. The two-sided \(p\)-values were 0.855 for the corrected regression and 0.856 for the full rescaled shuffle.

\subsection{How often would we reject if there were no spillovers?}

For speeches, the exact rate is unknown. Even under the null, we do not know how the 152 recipients of the citizen briefing would have spoken under the firm briefing. Fixing all controls fixes every briefing and exposure. Theorem~\ref{thm:student} lets us use all controls but cannot assure accuracy for these speech outcomes.

We do know all 309 delegates' 2016 vote shares. Holding them fixed, we drew 10,000 independent assignments of the 2019 briefings. Each time we identified controls, recomputed exposures, and refitted degree means. Both shuffle tests used the same 999 fresh permutations per assignment, counting ties and applying the plus-one adjustment.

\begin{table}[!htbp]
\centering
\caption{Two-sided rejection percentages at nominal 5\% in the Vietnam replay. Regression uses HC0 before correction. Both corrections use the direct estimate. Exact 95\% binomial intervals include Monte Carlo uncertainty from sampling permutations.}\label{tab:vnsize}
\begin{tabular}{@{}lcc@{}}
\toprule
Method & Uncorrected (\%) & Corrected (\%)\\
\midrule
Regression & 16.01 \ (15.30, 16.74) & 4.98 \ (4.56, 5.42)\\
Exposure shuffle & 13.04 \ (12.39, 13.72) & 5.10 \ (4.68, 5.55)\\
\bottomrule
\end{tabular}
\end{table}

Both uncorrected tests rejected more than twice as often as intended (Table~\ref{tab:vnsize}). Delegates from the same province tended to have similar vote shares even after centering by degree. In \eqref{eq:distortion}, adjacency adds \(0.177\) to the variance ratio and shared neighbors add \(0.385\), giving \(V_D/V_P\approx1.562\). Theorem~\ref{thm:calibration} thus predicts overrejection. HC0 and the full ordinary shuffle share a first-order rate, but their rates can differ on this finite roster, where we also sample the shuffles.

Both corrections brought rejection close to 5\%. Clustering by province with the CR1 adjustment \citep{cameronmiller} gave 9.02\%. The distance-two test rejected 5.01\% of the time, just 0.03 percentage points more than the direct test (paired Monte Carlo standard error 0.14). This replay gives little reason to prefer either variance estimate for these vote shares.

Does using all controls improve power? We simulated a positive spillover by adding each control's exposure to their standardized 2016 vote share (Section~\ref{supp:vnbench}). The upper-tail corrected regression test had greater power than a test that reserved a subset of controls. Its advantage over a test using controls common to two assignments disappeared after we calibrated cutoffs on separate null draws. These simulations do not measure power to detect changes in speech.

\section{An exact benchmark in a social-learning experiment}\label{sec:social}

In Vietnam, fixing the controls left no assignments to vary. In the following experiment, different people supply the exposures and the outcomes. We can hold every recipient's assignment fixed and still vary what the senders observe. The direct formula then gives the exact conditional variance. This lets us isolate the error from using a normal or rescaled permutation reference.

In \emph{An experiment on social mislearning}, Eyster et al. (\href{https://doi.org/10.5282/ubm/epub.58086}{2018, discussion paper~73}, Sec.~2 and note~33) gave each participant a private signal, the number of heads minus the number of tails in 100 independent fair tosses. Participants estimated the sum of their own signal and all earlier signals. Four senders reported simultaneously. Four recipients then saw the same four reports and entered their estimates. A report could differ from the sender's private signal.

Each session lasted three games. To limit repeated observations we used the first two periods of games 1, 4, 7, 10, 13, 16, and 19 (Eyster et al., \href{https://rabin.scholars.harvard.edu/resource/erw2pdf}{2015, preliminary version of the same paper}, pp.~9--10 and Appendix~B.2). We call each game a room. The tests do not adjust for our retrospective choice of games, outcome, or tail.

We condition on the 56 signal magnitudes. Seven signals are zero and remain fixed. Omitting their vertices leaves 26 senders and 23 recipients. By symmetry each nonzero signal has either sign with probability \(1/2\). The signs remain independent because we condition separately on each magnitude. We call positive signs treatment and negative signs control. In each room we link every retained sender to every retained recipient. A recipient's exposure is the fraction of retained senders with positive private signals.

\subsection{Holding the recipients fixed}

We measure a recipient's adjustment by subtracting the private signal from the reported estimate. We condition further on all recipients' signs. Under \eqref{eq:controlnull}, each of the 13 negative-signal recipients would make the same adjustment under any reassignment of sender signs. We compare these adjustments within recipient degree. To use \eqref{eq:score} we give senders an analysis outcome of zero and stratify by role and degree. This convention places no restriction on what senders report.

The direct estimate gives the exact conditional variance here, even if recipients share only some senders. Indeed, whenever all edges join the two roles, we can collect terms in the score by sender \(j\) to obtain
\[
 h_j=\sum_{i\in N(j):C_i=1}\frac{w_i}{d_i},
 \qquad S=\sum_{j\ \mathrm{sender}} h_j(Z_j-p).
\]
Fixing recipient assignments fixes the weights under the null. Independent Bernoulli sender assignments with common probability \(p\) therefore give conditional variance \(pq\sum_j h_j^2\). This equals \(\widehat V_D\) in \eqref{eq:fast} because \((Af)_j=h_j\) on senders, \(Af\) vanishes on recipients, and \(f^\top Af=0\).

In room \(c\), let \(U_c\) sum the centered adjustments of control recipients and let \(B_c\) count positive signals among the \(d_c\) retained senders. Each sender has weight \(U_c/d_c\). Since the \(B_c\) are independent \(\mathrm{Binomial}(d_c,1/2)\) variables,
\[
 S=\sum_c U_c\left(\frac{B_c}{d_c}-\frac12\right),
 \qquad
 \widehat V_D=\sum_c\frac{U_c^2}{4d_c}\approx1{,}110.71.
\]
The 13 control recipients share exposures within rooms. Games 4 and 10 alone account for 85.2\% of the conditional null variance of \(S\) (Section~\ref{supp:social}).

Here the distance-two estimate has the same conditional mean but varies with sender assignments. Put \(\Delta_c=U_c(B_c/d_c-1/2)\). Recipients in the same room share senders, and different rooms are disconnected. Hence \(\widehat V_2=\sum_c (\Delta_c)^2\), while \(S=\sum_c \Delta_c\). A large room contribution to the score also increases this denominator. The estimate was \(776.49\) on the observed assignment and has conditional standard deviation \(826.11\) (Section~\ref{supp:social}).

The ordinary shuffle can assign different exposures to recipients who saw the same four reports. Its variance on the observed assignment was only \(281.87\), so rescaling nearly doubles the shuffled scores.

\subsection{Comparing the tests with exact reassignment}

Only six rooms contain control recipients. Four have four retained senders and two have three, giving \(5^4\,4^2=10{,}000\) possible count profiles. To obtain the exact two-sided \(p\)-value, we sum the probabilities of the profiles for which \(|S|\) reaches or exceeds the observed value \(761/18\). To find each test's rejection rate under the null, we sum the probabilities of all profiles on which it rejects (Section~\ref{supp:social}).

\begin{table}[!htbp]\centering
\caption{Two-sided tests in the social-learning experiment. Rejection rates at nominal 5\% use the exact conditional distribution of sender signs, fixing recipient signals and sender magnitudes. The corrected regression and rescaled shuffle use the direct estimate.}\label{tab:social}
\begin{tabular}{@{}lrr@{}}\toprule
Test & Observed \(p\)-value & Null rejection rate (\%)\\ \midrule
Ordinary exposure shuffle & 0.0024 & 33.78\\
Corrected regression & 0.2046 & 4.63\\
Full rescaled shuffle & 0.2173 & 4.39\\
Distance-two test & 0.1292 & 0.41\\
Exact conditional assignment test & 0.2182 & 4.93\\ \bottomrule
\end{tabular}
\end{table}

Only the ordinary shuffle rejects on the observed assignment (Table~\ref{tab:social}). With the conditional variance known, both corrected references give rejection rates close to 5\%. The distance-two test is highly conservative here. With \(k\) nonzero room contributions, Cauchy--Schwarz bounds its absolute statistic by \(\sqrt{k}\), so rejection requires at least four contributing rooms. We would use exact reassignment here. It retains every control recipient and guarantees finite-sample validity for fixed analysis choices.

What might this test miss? For 11 of the 13 control recipients, the adjustment equaled the sum of the four reports they saw. In games 1 and 10, two of four sender signals were positive in each room, yet the reports summed to 2 and 8, respectively. A test based on the fraction positive cannot distinguish these exposures. The high frequency of exact sums is descriptive evidence that recipients used the reports. An exact reassignment test using report totals would require knowing what senders would report under other signal assignments. The recipient null does not supply those reports.

\section{Discussion}\label{sec:discussion}
A single briefing can enter several delegates' exposures, and several recipients can see the same reports. This dependence helps explain why individual robust standard errors and exposure shuffles can agree even when both tests are poorly calibrated. On the ring in Figure~\ref{fig:cycle}, rearranging the same outcomes changes the direction of the error.

What would rejection tell us about treatment effects? The sharp null that no assignment affects any outcome implies \eqref{eq:controlnull}. Rejecting \eqref{eq:controlnull} therefore gives evidence against that sharp null. Under the sharp null, all outcomes are known under every reassignment, so one could also test it directly by exact randomization inference. A delegate could respond only to colleagues' briefings, however, so rejection need not imply a direct effect of the delegate's own briefing. Conversely, a delegate could respond only to their own briefing and satisfy \eqref{eq:controlnull}. Failure to reject also leaves open spillovers onto treated units.

Independent assignment helps interpret the direct effect. Write \(\mathbf{Z}_{-i}\) for all assignments except \(i\)'s and \(Y_i(a,\mathbf{Z}_{-i})\) for the outcome with \(Z_i\) set to \(a\). Since \(\mathbf{Z}_{-i}\) has the same distribution in both arms,
\[
 \mathbb E[Y_i\mid Z_i=1]-\mathbb E[Y_i\mid Z_i=0]
 =\mathbb E\!\left[Y_i(1,\mathbf{Z}_{-i})-Y_i(0,\mathbf{Z}_{-i})\right].
\]
Averaging over units gives the average direct effect at treatment probability \(p\) \citep{huliwager}. This identity concerns expectations over assignments. Testing whether the average direct effect is zero requires a separate analysis because common assignments can induce dependence across outcomes. Our variance correction calibrates the exposure score among controls. A nonsignificant spillover test cannot justify ignoring interference in a subsequent analysis.

We prefer an exact conditional test when it leaves informative comparisons, as in the social-learning experiment. In Vietnam, fixing all controls fixes every briefing. Reserving a subset for comparison can restore exact inference at a possible cost in power. For an analysis using all controls, we recommend the analytical correction. It avoids permutations and matches the limiting power of the full rescaled shuffle at fixed \(p\) against the local alternatives in Section~\ref{sec:power}. Proposition~\ref{prop:local} leaves open finite-sample differences in power.

The R package \texttt{spilloverTest} offers both tests. Its function \texttt{spillover\_test} defaults to a two-sided analytical test within degree, using the direct estimate for \(p\le1/2\) and normalization otherwise. Theorem~\ref{thm:uniform} covers this prespecified rule and normalization throughout the range. Neither choice is guaranteed to perform best in a given experiment. The summary reports how many strata have variation in both outcomes and exposures among controls and how many edges join two controls. A positive value of \texttt{B} also requests a Monte Carlo rescaled shuffle (Section~\ref{supp:mc}). Choose the reference before analysis. Selecting the smaller \(p\)-value would require separate justification.

The distance-two test shares the fixed-probability rate. We favor the design weights because they average over neighbors' assignments and yield a bound with a constant independent of \(p\) under our rule. We have no such bound here for distance-two products. Table~\ref{tab:methods} illustrates how the arrangement of outcomes affects the comparison.

Continuous covariates can help predict outcomes without dividing the sample into finer strata. For example, use historical data to predict each unit's outcome under control. Fix these predictions \(\widetilde y_i\) before assignment and apply the test, including centering and variance estimation, to \(Y_i-\widetilde y_i\). Subtracting the same prediction under every assignment preserves all within-unit contrasts and hence the null. The assumptions must hold for the adjusted baselines \(y_i-\widetilde y_i\). For binary outcomes and predictions in \([0,1]\), the adjusted baselines lie in \([-1,1]\), so \(B_y=2\) is a valid range bound in Section~\ref{sec:accuracy}. Fitting the model to the observed control outcomes would require separate justification.

A pretreatment replay checks calibration for that outcome alone. A large roster gives little reassurance if a few people account for most baseline variation or determine most exposures. For fixed treatment totals, cluster assignment, or unequal probabilities, one would need to derive the corresponding covariance weights and reassess the approximation.

The same assignment selects the controls and determines their exposures. Accounting for both roles lets us correct either test while retaining every observed control.

\section*{Acknowledgments}\addcontentsline{toc}{section}{Acknowledgments}
I thank Dylan Small for feedback on earlier drafts and for teaching me the basics of causal inference. I used OpenAI's ChatGPT (GPT-6.2 Astra) to assist with developing and checking mathematical arguments, designing numerical comparisons, writing and testing R code, and suggesting wording and revisions throughout the manuscript. I also used ChatGPT to help develop and test the R package and check consistency across the revised materials.

\noindent I have independently reviewed and verified the mathematical arguments, computational methods, and reported results, and take full responsibility for the manuscript.

\section*{Author's statements}\addcontentsline{toc}{section}{Author's statements}
\noindent\textit{Author contributions.} The author confirms the sole responsibility for the conception of the study, presented results and manuscript preparation.

\noindent\textit{Research funding.} The author received a University of Pennsylvania doctoral stipend and no project-specific funding.

\noindent\textit{Conflict of interest.} The author states no conflict of interest.

\noindent\textit{Data and code availability.} The R scripts, seeds, and instructions for reproducing the figure and tables are available from the author on request. The scripts use a standalone implementation of \texttt{spillover\_test}. The R package \texttt{spilloverTest} (version 0.1.1) implements the same tests and includes documentation and examples. We used Malesky E.J., Todd J.D., Tran A. (2022), \emph{Replication Data for: Can Elections Motivate Responsiveness in a Single-Party Regime? Experimental Evidence from Vietnam}, Harvard Dataverse, V1, \href{https://doi.org/10.7910/DVN/JPVEX5}{doi:10.7910/DVN/JPVEX5}, file 6316596. The 56 social-learning records were transcribed from Eyster et al. (\href{https://rabin.scholars.harvard.edu/resource/erw2pdf}{2015, preliminary version}, Appendix~B.2).

\clearpage
\begingroup
\fontsize{11pt}{13.2pt}\selectfont
\setlength{\bibsep}{3pt}
\pdfbookmark[1]{References}{works}

\endgroup

\newgeometry{left=.96in,right=.96in,top=.87in,bottom=.9in}
\setlength{\parskip}{1.5pt}
\setlength{\emergencystretch}{2em}
\AddToHook{env/table/begin}{\setlength{\belowcaptionskip}{14pt}}
\setcounter{section}{0}
\setcounter{equation}{0}
\setcounter{table}{0}
\setcounter{lemma}{0}
\setcounter{theorem}{0}
\renewcommand{\thesection}{S\arabic{section}}
\renewcommand{\theequation}{S\arabic{equation}}
\renewcommand{\thetable}{S\arabic{table}}
\renewcommand{\thelemma}{S\arabic{lemma}}
\renewcommand{\thetheorem}{S\arabic{theorem}}
% Keep hyperlink destinations distinct from those in the article.
\renewcommand{\theHsection}{supp.\arabic{section}}
\renewcommand{\theHequation}{supp.\arabic{equation}}
\renewcommand{\theHtable}{supp.\arabic{table}}
\renewcommand{\theHlemma}{supp.\arabic{lemma}}
\renewcommand{\theHtheorem}{supp.\arabic{theorem}}
\newcommand{\E}{\mathbb E}
\newcommand{\Prob}{\mathbb P}
\newcommand{\Var}{\operatorname{Var}}
\newcommand{\vh}{\widehat V_D}
\pdfbookmark[0]{Supplementary material}{supplement}
\begin{center}
{\large Supplementary material}\\[5pt]
{\LARGE\bfseries Calibrating regression and permutation tests for network spillovers}\\[6pt]
Collin Free
\end{center}
\noindent Section~\ref{sec:shuffleproof} proves the estimates behind Lemmas~\ref{lem:fit-main} and~\ref{lem:ref-main} of the article. Lemmas~\ref{lem:normal} and~\ref{lem:transfer} give the general forms used for Theorems~\ref{thm:calibration}--\ref{thm:uniform}. For the fixed-probability results one can read Sections~\ref{supp:score}--\ref{supp:fixed} and then continue with Section~\ref{supp:normal}. Section~\ref{supp:roots} treats the estimated variance when the treatment probability varies.
\begin{center}
\begin{tabular*}{.98\linewidth}{@{}l@{\extracolsep{\fill}}lr@{}}\toprule
Proof or calculation & Article & Page\\\midrule
\hyperref[sec:shuffleproof]{S1. Calibration with estimated means and variances} & Theorems~\ref{thm:calibration}--\ref{thm:uniform} & \pageref{sec:shuffleproof}\\
\hyperref[supp:sharp]{S2. Sharpness and the limits of calibration} & \hyperref[sec:accuracy]{Section 5} & \pageref{supp:sharp}\\
\hyperref[supp:support]{S3. Sampled shuffles and local power} & \hyperref[sec:direct]{Section 4} & \pageref{supp:support}\\
\hyperref[supp:applications]{S4. Calculations for the examples} & \hyperref[sec:accuracy]{Sections 5--7} & \pageref{supp:applications}\\
\hyperref[supp:compare]{S5. Comparing variance estimates} & \hyperref[sec:compare]{Section 5.4} & \pageref{supp:compare}\\\bottomrule
\end{tabular*}
\end{center}
\section{Calibration with estimated means and variances}\label{sec:shuffleproof}

\subsection{The score and its variance}\label{supp:score}
Under the null in (1), each unit's outcome under control is fixed. The assignment vector $\mathbf{Z}=(Z_1,\ldots,Z_n)^\top$ in Section~\ref{sec:theory} determines both the set of controls in (2) and their exposures. Its entries are independent Bernoulli variables with common probability $p$. For an index set $I$, $\mathbf{Z}_{-I}$ contains the assignments outside $I$. We write $\mathbf{Z}_{-i}$ when $I=\{i\}$. The $G$ prespecified nonempty strata may mix degrees. Unless marked with $\pi$ for shuffles given the data, probabilities and expectations refer to assignment. Write $v=pq$ and $W=D^{-1}A$ as in the article. Throughout Section~\ref{sec:shuffleproof} divide the population-centered outcomes by $M_u>0$, retaining the notation $u_i$ for these values. Then $\max_i|u_i|=1$, $H=\sum_i u_i^2$, and for controls $w_i=u_i-\bar u_{C,g}$ and $x_i=E_i-\bar E_{C,g}$. Set both deviations to zero off the control set and take empty averages as zero. Scores scale by $1/M_u$ and variances by $1/M_u^2$, so decisions are unchanged. In these units
\[
 S=\sum_i w_i(E_i-p),\quad S_0=\sum_i C_i u_i(E_i-p),
 \quad V=V_D=\Var(S_0).
\]

For any fixed $f$ put $h=D^{-1}f$ and $\xi_i=Z_i-p$. Recall the orthogonal expansion proved in Section~\ref{sec:variancecomparison},
\begin{equation}\label{eq:sorthog}
 \sum_i C_i f_i(E_i-p)
 =q\sum_j(Ah)_j\xi_j-
   \sum_{i<j:\,i\sim j}(h_i+h_j)\xi_i\xi_j .
\end{equation}
Its variance is $q^2v\|Ah\|^2+v^2h^\top(D+A)h=f^\top K f$. For $f=u$ put $b=D^{-1}u$, $X=b^\top Db$, $Y=\|Ab\|^2$, $t=b^\top Ab/X$, and $B_+=X(1+t)$. Since $|t|\le1$ and $Xt^2\le Y\le d_{\max}X$ by Section~\ref{sec:normalized} of the article and the bound $\sum_j(Ab)_j^2\le\sum_j d_j\sum_{i\sim j} b_i^2\le d_{\max}X$, with $V_P=qvX$,
\begin{equation}\label{eq:scomparison}
 \min(q/4,p/2)\le qt^2+p(1+t)
 \le\frac{V_D}{V_P}=q\frac{Y}{X}+p(1+t)
 \le qd_{\max}+2p .
\end{equation}
For the first inequality use $t^2\ge1/4$ if $t\le-1/2$ and $1+t\ge1/2$ otherwise. Write $T_g=\sum_{i\in g}u_i^2$ and
\[
 c_g^*=\frac{v}{n_g}\sum_{i\in g}d_i^{-1},\qquad
 V_*=q\sum_g c_g^*T_g .
\]
Both $V_P$ and $V_*$ lie between $qvH/d_{\max}$ and $qvH$. They coincide for equal-degree strata. We use
\begin{equation}\label{eq:scales}
 V=q^2vY+v^2B_+,\qquad v^2 q X\le4V,\qquad p^2 q^2 B_+\le V,\qquad V\lesssim qvH .
\end{equation}
Indeed $\min(q/4,p/2)\ge pq/4$ in \eqref{eq:scomparison}. At fixed $p$ all three targets $V,V_P,V_*$ are comparable to $H$.

At fixed $p$ the direct bounds allow growing $G$, with constants depending only on $p,d_{\max}$. In uniform bounds the constants depend only on $G,d_{\max}$.

\subsection{The effect of estimating stratum means}\label{supp:centering}
For a function $F$ of the assignments, let $F^{(i)}$ use a fresh independent coin at vertex $i$ and put
\[
 \nabla_iF=F-F^{(i)},\quad \mathcal D(F)=\sum_i\mathbb E(\nabla_iF)^2,\quad
 R=S-S_0,\quad \eta=\sqrt G+|\mathbb E R|.
\]
We use the following identities and bounds in both regimes. Here $F_{-i}$ denotes the statistic after setting $C_i=0$ and recomputing affected quantities.
\begin{equation}\label{eq:delete}
 \mathcal D(F)=2p\,\E\sum_{i:C_i=1}(F-F_{-i})^2,\qquad
 \Var F\le\mathcal D(F)/2 .
\end{equation}
Given all coins except $i$, each direction of a change on redraw has probability $pq$. For the inequality, reveal coins in order. The $i$th martingale difference of $F$ is the conditional expectation of $F-\E(F\mid \mathbf{Z}_{-i})$ given the first $i$ coins, by independence. Jensen's inequality bounds its second moment by $\E\Var(F\mid \mathbf{Z}_{-i})=\E(\nabla_iF)^2/2$. Sum over orthogonal increments. Write $\|F\|_r=(\E|F|^r)^{1/r}$.

Let $N=n_g$, $m=m_g$ and put
\[
 U_g=\sum_{i\in g}C_i u_i,\quad L_g=\sum_{i\in g}C_i(E_i-p),\quad
 Y_g^*=\sum_{i\in g} C_i u_i^2,\quad P_g^*=\sum_{i\in g} C_i(E_i-p)^2 .
\]
Take empty ratios to be zero. Then $R=-\sum_g U_g L_g/m_g$. Both totals $U_g,L_g$ have mean zero by centering and the independence of $C_i,E_i$. We have $\E U_g^2\le Nq$ and $\E L_g^2\lesssim Nqv$. For the latter, each summand has second moment $qv/d_i$, and only pairs at distance at most two can covary. Bound each covariance by half the sum of the two variances. For $F=U_g,L_g$, put $\lambda=Nq$. Since $|F|\le m$,
\[
 \left|\frac F{\sqrt m}-\frac F{\sqrt\lambda}\right|
 \le\frac{|m-\lambda|}{\sqrt\lambda},\qquad
 \E\frac{F^2}{m}\le\frac{2(\E F^2+\Var m)}{\lambda}\lesssim1 .
\]
These bounds also cover singleton and empty control samples.

Cauchy--Schwarz gives $\E|U_g L_g/m|\lesssim1$. Deleting a control in $g$ changes $U_g,L_g$ by at most $1,1+d_{\max}$ respectively. Subtracting the fractions gives a change in $U_gL_g/m$ bounded by $C(|L_g|+|U_g|+1)/m$. Indeed, for $m\ge2$ the numerator changes by at most $C(|L_g|+|U_g|+1)$ and the change of reciprocal times $|U_g L_g|$ is at most $2|L_g|/m$ since $|U_g|\le m$. For $m=1$ the new term is zero. Among controls outside $g$, only neighbors of the $m$ controls can change $L_g$. There are at most $d_{\max}m$ such deletions, each costing at most $d_{\max}|U_g|/m$ in the ratio. The sum of squared changes for this stratum is therefore $O((L_g^2+U_g^2+1)/m)$, with bounded expectation. A deletion affects at most $1+d_{\max}$ strata. Squaring their sum and applying \eqref{eq:delete} gives
\begin{equation}\label{eq:fitmeans}
 |\E R|\lesssim G,\qquad \mathcal D(R)\lesssim G,\qquad
 \|R\|_2\lesssim\eta,\qquad
 |\Var S-V|\le 2\sqrt V\,\|R\|_2+\|R\|_2^2 .
\end{equation}

The monomials of \eqref{eq:sorthog} at $f=u$ are orthogonal, with bounded coefficients. Redrawing a coin doubles the sum of variances of the terms containing it in the expected squared difference. Hence $\mathcal D(S_0)\le4V$. For $V\ge1$, $\E S_0^4\lesssim V^2$. To see this, connect terms sharing a coin and properly color that bounded-degree graph with a bounded number of colors. Terms of each color are independent and centered. If their variances sum to $V_j$, expanding the fourth power gives at most $CV_j+3V_j^2$, since each term is bounded. Sum the fourth norms by the triangle inequality and use $\sum_j V_j=V$. At fixed $p$ and $\eta\le\sqrt H$ we also have $\|S\|_2^2+\mathcal D(S)\lesssim H$ by \eqref{eq:fitmeans}.

The centering correction has mean zero if each within-stratum submatrix of $W$ has constant row sums and constant column sums. In $\mathbb E[U_gL_g/m_g]$ a neighbor outside the stratum contributes zero by independence. For distinct $i,j$ inside it, $\mathbb E[U_g C_i(Z_j-p)/m_g]$ is a linear combination of $u_i,u_j$ with coefficients depending only on $N,p$. Indeed, on expanding $U_g$, exchangeability gives the same coefficient to every $u_k$ with $k\ne i,j$. These values sum to $-u_i-u_j$. For $N=2$ there are no other terms. Summing with weights $W_{ij}$ therefore gives a constant times $\sum_{i\in g}u_i=0$ by the two sum conditions. On disjoint cliques, grouping by exact degree alone satisfies both conditions. Subdividing a degree group can destroy this symmetry.

\subsection{Variance bounds for fixed treatment probability}\label{supp:fixed}
Here we use the fixed-$p$ regime, so constants may depend on $p$ and $d_{\max}$. Take $\eta\le\sqrt H$ since otherwise the fixed-$p$ probability bounds below are automatic.
Let $Q_{Yg}=\sum_{i\in g}w_i^2$, $Q_{Eg}=\sum_{i\in g}x_i^2$ and $Q_E=\sum_g Q_{Eg}$. Set $\widehat\beta=S/Q_E$ when $Q_E>0$. Write $\operatorname{dist}(i,j)$ for graph distance, infinite across components, and $r_i=w_i/q$. The estimates are
\begin{align*}
 \widehat V_D&=r^\top Kr-p\sum_i K_{ii}r_i^2,
 &\widehat V_2&=\sum_{\operatorname{dist}(i,j)\le2}w_iw_j(E_i-p)(E_j-p),\\
 \widehat V_{\rm HC0}&=\sum_i x_i^2(w_i-\widehat\beta x_i)^2,
 &\widehat V_P&=\sum_{g:m_g\ge2}\frac{Q_{Yg}Q_{Eg}}{m_g-1}.
\end{align*}
The distance sum includes the diagonal and both orders of distinct pairs. Set the HC0 estimate to zero when $Q_E=0$, which counts as an invalid regression. For each estimate the second row gives its target.
\[
\begin{array}{c|cccc}
\widehat M&\widehat V_D&\widehat V_2&\widehat V_{\rm HC0}&\widehat V_P\\ \hline
 M&V_D&V_D&V_P& V_*
\end{array}
\]
Under $\eta\le\sqrt H$ we construct a nonnegative $J$ common to all columns such that
\begin{equation}
 |\widehat M-M|\lesssim J,\quad
 \|J\|_2\lesssim\sqrt{GH},\quad\mathcal D(J)\lesssim H ,
 \label{eq:commonenvelope}
\end{equation}
where the first inequality may exclude a single event of probability $O(G/H)$.

In the original units, let $P$ be the projection removing stratum means, so $Py=u$. Since $\pi_{ij}=\E(C_i C_j)>0$, $\sum_{i,j} C_i C_j (PKP)_{ij}Y_iY_j/\pi_{ij}$ is unbiased for $y^\top PKPy=V_D$ even with unknown means. It can change under stratum shifts. We return to the scaled units and fitted estimates.

First replace $w_i$ by $C_i u_i$ to form $\widetilde V_D,\widetilde V_2$. In $\widetilde V_D$, each off-diagonal product receives the factor $C_iC_j/q^2$ and each square receives $(1-p)C_i/q^2=C_i/q$, both of mean one. Thus $\mathbb E\widetilde V_D=V_D$. In $\widetilde V_2$ the omitted terms of $S_0^2$ have mean zero because at distance greater than two the two centered score contributions use disjoint sets of coins. Hence $\mathbb E\widetilde V_2=V_D$. Put $B_0=\sum_i C_i u_i^2(E_i-p)^2$, with expectation $V_P$. For each $F$ among these three sums, $\mathcal D(F)\lesssim H$. Indeed a coin changes only a bounded number of terms. Each term is bounded in absolute value by a constant times $|u_i u_j|$ for a pair at distance at most two, including $i=j$, and depends on a bounded number of coins. Sum the squared bounds using $u_i^2u_j^2\le u_i^2$. Efron--Stein gives $\|F-\mathbb EF\|_2\lesssim\sqrt H$.

Define $J=|S|+\sum_F|F-\mathbb EF|+\sum_g J_g$, summing over those three quantities $F$, with
\begin{align*}
 J_g= |U_g|+|Y_g^*-qT_g|+
 \frac{T_g}{n_g}\Big(|L_g|+|P_g^*-qn_gc_g^*|+|m_g-qn_g|+1\Big).
\end{align*}
The first two centered totals per stratum have squared $L^2$ norms and replacement sums bounded by a constant times $T_g$, by independent sampling. Each centered total in parentheses has both bounds of order at most $n_g$. Indeed $\mathbb E P_g^*=qn_gc_g^*$ by independence of $C_i,E_i$ and $\operatorname{Var}(E_i)=v/d_i$. A redraw changes each total by a bounded amount, and at most $(1+d_{\max})n_g$ coins matter. Apply Efron--Stein for the second moment. Since absolute values are 1-Lipschitz and $T_g^2/n_g\le T_g$, we have $\|J_g\|_2^2+\mathcal D(J_g)\lesssim T_g$. A single redraw affects at most $1+d_{\max}$ strata. Cauchy--Schwarz therefore gives
\[
 \Big\|\sum_g J_g\Big\|_2^2\le G\sum_g\|J_g\|_2^2\lesssim GH,\qquad
 \mathcal D\Big(\sum_g J_g\Big)\le(1+d_{\max})\sum_g\mathcal D(J_g)\lesssim H.
\]
The bounds for $S$ and the three $F$ give the same two bounds for $J$.

We check the pointwise claims. Estimating the control means changes the outcome vector on controls by $\sum_g|U_g|$ in $\ell^1$. The two network quadratic forms have bounded inputs and symmetric matrices $B$ with bounded absolute row sums, since each row has bounded entries supported within distance two. Apply $a^\top Ba-c^\top Bc=(a-c)^\top B(a+c)$ to bound each change by $O(\sum_g|U_g|)$.

Independently in each stratum, permute the control exposures uniformly and let $S^\pi=\sum_{i:C_i=1}w_i x_{\pi(i)}$. For a uniform shuffle in a stratum with $m\ge2$, each permuted centered exposure has variance $Q_{Eg}/m$. The common covariance at distinct positions is $-Q_{Eg}/[m(m-1)]$ because the sum is zero. Since $\sum_{i:C_i=1,\,i\in g}w_i=0$, the variance of the stratum score is $Q_{Yg}Q_{Eg}/(m-1)$. Independence across strata gives $\mathbb E_\pi S^\pi=0$ and $\operatorname{Var}_\pi(S^\pi)=\widehat V_P$. For the two factors,
\[
 Q_{Yg}=Y_g^*-U_g^2/m,\qquad Q_{Eg}=P_g^*-L_g^2/m .
\]
The first correction is at most $|U_g|$. Set $a_g=Q_{Eg}/(m-1)$ for $m\ge2$ and zero otherwise. It is bounded and
\[
 |a_g-c_g^*|\lesssim
 (|P_g^*-qNc_g^*|+|L_g|+|m-qN|+1)/N .
\]
For $m\ge2$ and $m\ge qN/2$, multiply the left side by $m-1\ge qN/4$ and use
\[
 (m-1)(a_g-c_g^*)=(P_g^*-qNc_g^*)-L_g^2/m+(qN-m+1)c_g^*,
 \qquad L_g^2/m\le|L_g|.
\] If $m<qN/2$ then $|m-qN|\ge qN/2$. If $m<2$ then $|m-qN|+1\ge qN$. These cases use only $0\le a_g\le2$. Consequently
\[
 |a_g Q_{Yg}-q c_g^* T_g|
 \le a_g(|Y_g^*-qT_g|+|U_g|)+qT_g|a_g-c_g^*|\lesssim J_g .
\]

For HC0, first ignore slope fitting. On controls $|x_i^2-(E_i-p)^2|\le2|L_g|/m$, so exposure centering in $B_0$ costs at most $2T_g|L_g|/m$ in each stratum. This is bounded by a constant times $(T_g/N)(|L_g|+|m-qN|)$ by the same count split. Replacing $u_i$ by $w_i$ then costs $O(\sum_g|U_g|)$ since $|x_i|\le1$ and $|w_i^2-u_i^2|\le3|U_g|/m$ on controls. To control slope fitting, we use
\[
 \mathbb P\{Q_E<qvn/(2d_{\max})\}\lesssim G/n .
\]
Indeed $\sum_g P_g^*$ has mean at least $qvn/d_{\max}$ and variance $O(n)$ since a redraw changes at most $1+d_{\max}$ bounded terms. Also $\mathbb E\sum_g L_g^2/m_g=O(G)$ by the bound for $F=L_g$ above. A shortfall of $qvn/(2d_{\max})$ requires the first sum to fall below its mean by at least $qvn/(4d_{\max})$ or the correction to exceed that threshold. Apply Chebyshev to the first event and Markov to the second. Since $H\le n$, this exception has probability $O(G/H)$. On the complementary event, the squared weighted residual norm changes on fitting the slope by at most
\[
 2\sqrt H\,|\widehat\beta|\sqrt{Q_E}
 =2\sqrt H\,|S|/\sqrt{Q_E}\lesssim |S|.
\]
Indeed $w$ is the residual after projecting the controls' $u_i$ on stratum indicators. Subtracting $\widehat\beta x$ projects out the remaining exposure direction. Thus $\|w-\widehat\beta x\|\le\|w\|\le\sqrt H$. Multiplying componentwise by $x_i$ cannot increase the norm since $\max|x_i|\le1$. Apply the difference of squares and the triangle inequality to the weighted norms. This proves \eqref{eq:commonenvelope}. We also obtain $Q_{Eg}=qn_gc_g^*+O_{\mathbb P}(\sqrt{n_g})$, since $P_g^*$ has variance $O(n_g)$ and $\mathbb E(L_g^2/m_g)=O(1)$.

\subsection{A variance bound uniform in the assignment probability}\label{supp:roots}
Here and in the uniform claims below, constants depend only on $d_{\max},G$. With $f_i=w_i/d_i$, take $X_c,U,T,W_c,\rho$ as in the article. A subscript $0$ denotes evaluation at $f_i^0=C_i b_i$ using the same realized control edges. Put
\[
 \tau=q^2X,\quad \beta_+=q^2B_+,\quad L=v(U-pX_c),\quad L_0=v(U_0-pX_0).
\]
By independent inclusion, $\E X_0=qX$, $\E T_0=\tau$, and $\E W_0=\beta_+$. Moreover,
\[
 L_0/v=q X_0+\sum_{i\ne j}(A^2)_{ij}C_iC_j b_i b_j,\qquad \E L_0=q^2vY .
\]
The coefficients in the sum have squared total $O(X)$, since $|b_j|\le1$ and the rows of $A^2$ have bounded sums. Each redraw affects only boundedly many terms, so the squared change is bounded by a constant times the sum of their squared changes. Each term involves at most two coins and its expected squared change is at most four times its second moment. The diagonal includes the coefficient $q$ and one control indicator, and the other terms require two controls. Thus
\[
 \mathcal D(L_0)\lesssim v^2(q^3X+q^2X)\lesssim V
\]
by \eqref{eq:scales}.

To control fitting and a possibly zero denominator together, put
\[
 Z_*=\sum_g\frac{|U_g|}{\sqrt{m_g}}+
 \sum_{F\in\{X_0,T_0,W_0\}}|\sqrt F-\sqrt{\E F}|.
\]
We form the three raw sums before refitting. For each raw $F$, deletion losses $a_i=F-F_{-i}$ are nonnegative and bounded, with $\sum_{i:C_i=1}a_i\le2F$ since each term uses at most two controls. Therefore
\[
 \sum_{i:C_i=1}(\sqrt F-\sqrt{F_{-i}})^2
 \le\sum_{i:C_i=1}a_i^2/F\lesssim1
\]
when $F>0$, and the left side vanishes when $F=0$. Deleting one of $m$ controls changes $|U_g|/\sqrt m$ by at most $2/\sqrt m$. The numerator costs at most $1/\sqrt m$, and changing the denominator costs at most $(m-1)(1/\sqrt{m-1}-1/\sqrt m)\le1/\sqrt m$ for $m>1$. The case $m=1$ is immediate. Hence the squared deletion differences of $Z_*$ sum to $O(1)$ on every assignment. By \eqref{eq:delete}, $\mathcal D(Z_*)\lesssim1$. Also $\E(\sqrt F-\sqrt{\E F})^2\le2\Var(\sqrt F)$ by expansion. Together with $\E(U_g^2/m_g)\lesssim1$ and bounded $G$, this gives $\E Z_*^2\lesssim1$. Each deletion changes $Z_*$ by a bounded amount, so
\[
 \sum_{i:C_i=1}(Z_*^2-Z_{*,-i}^2)^2
 \le(2Z_*+C)^2\sum_{i:C_i=1}(Z_*-Z_{*,-i})^2\lesssim 1+Z_*^2 .
\]
Apply \eqref{eq:delete} to $Z_*^2$ to obtain $\mathcal D(Z_*^2)+\E Z_*^4\lesssim1$.

On a given control set, $\|f-f^0\|^2\le\sum_g U_g^2/m_g\le Z_*^2$. The square roots of $X_c,U,T,W_c$ are norms of linear images of $f$ with operator norms at most $\sqrt{d_{\max}},d_{\max},\sqrt{d_{\max}},\sqrt{2d_{\max}}$, respectively. For the last two, each control appears in at most $d_{\max}$ edges and $(f_i+f_j)^2\le2(f_i^2+f_j^2)$. It follows that
\begin{equation}\label{eq:roots}
 |\sqrt{X_c}-\sqrt{qX}|+|\sqrt T-\sqrt\tau|
 +|\sqrt{W_c}-\sqrt{\beta_+}|\lesssim Z_* .
\end{equation}
In particular $\Prob(T\le\tau/2)\lesssim\tau^{-2}$ by the fourth moment, since then $\sqrt\tau-\sqrt T\ge(1-1/\sqrt2)\sqrt\tau$. Also $\sqrt{U_0}\le\sqrt{d_{\max}X_0}$. Subtraction of squares and $v\sqrt{qX}\le2\sqrt V$ give
\[
 v|X_c-qX|+|L-L_0|\lesssim \sqrt V Z_*+Z_*^2 .
\]

Set $s_\rho=\sqrt{1+\rho}$. Since $0\le W_c\le2T$, the identity $\sqrt{W_c}=s_\rho\sqrt T$ holds even at $T=0$. Thus $|s_\rho\sqrt\tau-\sqrt{\beta_+}|\lesssim Z_*$ by \eqref{eq:roots}. Since $\beta_+=(1+t)\tau$, multiplying by $p(s_\rho\sqrt\tau+\sqrt{\beta_+})\le p(2\sqrt{\beta_+}+C Z_*)$ gives
\[
 p\tau|\rho-t|\lesssim p\sqrt{\beta_+} Z_*+pZ_*^2
 \lesssim \sqrt V Z_*+Z_*^2
\]
by \eqref{eq:scales}. It matters here that the factor is $\sqrt{\beta_+}$, which may vanish even when $\tau$ is large. Compare
\begin{align*}
 \widehat V_N&=\max\{L,qvX_c\rho^2\}+pvX_c(1+\rho),\\
 V&=\max\{\E L_0,q^2vXt^2\}+pvqX(1+t).
\end{align*}
The second line uses $Y\ge Xt^2$. Since $vqX=p\tau$, $|\rho^2-t^2|\le2|\rho-t|$, and taking a maximum is 1-Lipschitz in the maximum norm, we have
\[
 |\widehat V_N-V|
 \le |L-\E L_0|+2v|X_c-qX|+2p\tau|\rho-t|.
\]
Indeed, the coefficients of the last two errors before bounding them by two are $q+2p$ and $2q+p$, respectively. This comparison holds even when $T=0$. Thus
\begin{equation}\label{eq:uniformJ}
 J=|L_0-\E L_0|+\sqrt V Z_*+Z_*^2,\qquad
 |\widehat V_N-V|\lesssim J,\qquad
 \E J^2+\mathcal D(J)\lesssim V+1 .
\end{equation}
The moment and redraw bounds follow by \eqref{eq:delete} and the estimates above, since absolute values do not increase differences. This proves the article's relative mean-square bound for $V\ge1$.

The direct estimator equals $L+pvX_c+p^2(W_c-T)$, since $W_c-T=f^\top Af$. The corresponding target is $\E L_0+pvqX+p^2(\beta_+-\tau)=V$. By \eqref{eq:roots} and $\beta_+\le2\tau$, the two edge errors total $O(q\sqrt X Z_*+Z_*^2)$. For $p\le1/2$ use $p^2\le v$ and \eqref{eq:scales} to get $|\vh-V|\lesssim J$ with the same $J$.

\subsection{A normal approximation with a random denominator}\label{supp:normal}
\begin{lemma}[Normal approximation]\label{lem:normal}
Take $T_M=S/\sqrt{\widehat M}$ for $\widehat M>0$ and zero otherwise. At fixed $p$, for the four pairs in Section~\ref{supp:fixed},
\begin{equation}\label{eq:allnormal}
 \sup_z|\Prob(T_M\le z)-\Phi(z\sqrt{M/V})|\lesssim\eta/\sqrt H .
\end{equation}
For $(\widehat V_N,V)$ at all $p$, and $(\vh,V)$ for $p\le1/2$, the bound is $C(d_{\max},G)/\sqrt V$. The same rates bound the normal approximation in \eqref{eq:allnormal} with $T_M^\circ=S_0/\sqrt M$ in place of $T_M$ and the probability of a cutoff crossing
$\Prob(\{T_M\ge z\}\triangle\{T_M^\circ\ge z\})$ uniformly in $z$. The probability of $\widehat M\le0$ is at most a constant times the squared rate. All bounds apply to strict inequalities too. With fixed $G$, bounded degrees, and the indicated upper bound tending to zero, $\widehat M/M\to1$ in probability, $\Var(S)/V\to1$, and $S/\sqrt V\Rightarrow N(0,1)$.
\end{lemma}

\begin{proof}
For the four fixed-$p$ comparisons take $J$ from \eqref{eq:commonenvelope}, and for the uniform cases use \eqref{eq:uniformJ}. In the former case $M\asymp V\asymp H$ and we may take $\eta\le\sqrt H$. In the latter $M=V$ and $\eta=O(1)$. We may assume $V\ge1$ and $\eta/\sqrt V\le1$, since otherwise the probability bounds are automatic up to constants. In either regime
\[
 \E J^2+\mathcal D(J)\lesssim \eta^2 V,\qquad
 |\widehat M-M|\lesssim J
\]
outside an event of probability $O(G/V)$ for the pointwise inequality. The moment and redraw bounds hold unconditionally. By Markov's inequality applied to $J^2$ and the sharper $\E J^2\lesssim GV$ in the fixed-$p$ case, we may also require $\widehat M\ge M/2$ at cost $O(G/V)$. This bounds the probability of invalid estimates as well.

For $S_0$ join monomials in \eqref{eq:sorthog} sharing a coin. The dependency degree and the absolute values of the monomials including their coefficients are bounded solely in terms of $d_{\max}$. By orthogonality their third absolute moments sum to at most $C V$. Theorem~2.1 of \citet{janisch} bounds the Kolmogorov distance to normal for a standardized sum by the maximum of $68.5k^2 A_3/V^{3/2}$ and $22.88k L/\sqrt V$, where $k$ bounds one plus the dependency degree, $A_3$ sums third absolute moments of the centered terms, and $L$ bounds their magnitudes. Consequently the error for $S_0/\sqrt V$ is $O(V^{-1/2})$ uniformly in $p$.

Outside the variance exception,
\[
 |S\sqrt{M/\widehat M}-S_0|\le\sqrt2|R|+
 \frac{|S_0|\,|\widehat M-M|}{\sqrt{\widehat M}(\sqrt M+\sqrt{\widehat M})}
 \le D_*:=C\bigl(|R|+|S_0|J/V\bigr).
\]
Define $D_*$ by the last expression everywhere. The comparison of $T_M$ with $z$ can change from that of $S_0$ with $x=z\sqrt M$ only on the exception or when $|S_0-x|\le D_*$. We bound this random interval without conditioning on the fitted variance.

To recover a sum of independent terms, properly color the original graph with at most $d_{\max}+1$ colors. For a color class $I$, condition on all coins outside $I$. No edge has both endpoints in $I$, so \eqref{eq:sorthog} becomes
\[
 S_0=\mu+\sum_{i\in I}a_i(Z_i-p),\qquad
 a_i=\sum_{j\sim i} C_j u_j/d_j-u_i(E_i-p),\qquad
 B^2=v\sum_{i\in I}a_i^2 .
\]
Here $\mu,B^2$ are the conditional mean and variance. By orthogonality, $\mathbb E B^2$ sums the variances of monomials containing an index in $I$. Summing over colors counts each linear term once and each edge term twice. Before observing any assignments, fix a color with $\mathbb E B^2\ge V/(d_{\max}+1)$. The choice can depend on the fixed baselines.

The $a_i$ may share neighbors. Each depends only on its neighbors' coins, so each $a_i^2$ is independent of all but at most $d_{\max}^2$ other such squares. Bounding every covariance by half the sum of the two variances, and using $|a_i|\le 1+d_{\max}$, gives
\[
 \operatorname{Var}(B^2)\lesssim v^2\sum_{i\in I}\mathbb E a_i^4
 \lesssim v\,\mathbb E B^2\le 2V .
\]
Let $\mathcal A=\{B^2\ge\mathbb E B^2/2\}$. Chebyshev gives $\mathbb P(\mathcal A^c)\lesssim 1/V$. This event depends only on outside coins. In the next argument we impose $\mathcal A$ alone. Conditioning also on the quality of $\widehat M$ could destroy independence inside $I$.

We first bound the probability of the random interval conditional on the outside coins. Fix a realization in $\mathcal A$ and interpret probabilities and expectations conditionally until we average over these coins. Put
\[
 X_i=a_i(Z_i-p)/B,\qquad W_I=\sum_{i\in I}X_i,\qquad
 a=(x-\mu)/B,\qquad \ell=D_*/B .
\]
The $X_i$ are independent and centered with total variance one and $|X_i|\le\delta=C'/\sqrt V$. For $i\in I$ set $\ell^{(i)}=D_*^{(i)}/B$, recomputing the entire radius after the redraw. A clipping argument following \citet[Section~5]{chenShao} gives
\begin{equation}
 \mathbb P(|W_I-a|\le \ell)\le 2\delta+\mathbb E[|W_I|\ell]
 +\sum_{i\in I}\mathbb E[|X_i|\,|\ell-\ell^{(i)}|].
 \label{eq:clip}
\end{equation}
To see this, clip $w-a$ to $[-\ell-\delta,\ell+\delta]$ to obtain $f_\ell(w)$. Use the same realized radius at $W_I$ and $W_I-X_i$. By monotonicity, $X_i[f_\ell(W_I)-f_\ell(W_I-X_i)]$ is nonnegative. On $|W_I-a|\le \ell$ both arguments are in the linear region, so the product equals $X_i^2$. Independence gives
\[
 \mathbb E\left|\sum_{i\in I}X_i^2-1\right|
 \le\left(\sum_{i\in I}\mathbb E X_i^4\right)^{1/2}\le\delta .
\]
It follows that the probability in \eqref{eq:clip} is at most
\[
 \delta+\mathbb E[W_I f_\ell(W_I)]
 -\sum_{i\in I}\mathbb E[X_i f_\ell(W_I-X_i)] .
\]
The first expectation is at most $\mathbb E[|W_I|\ell]+\delta$ since $\mathbb E|W_I|\le1$. In each remaining expectation subtract $X_i f_{\ell^{(i)}}(W_I-X_i)$. Its mean is zero because both the new radius and the partial sum together are independent of the old coin at $i$. The clip is 1-Lipschitz in its radius, proving \eqref{eq:clip}.

Extend $W_I,X_i$ by zero off $\mathcal A$. Conditional independence on $\mathcal A$ gives
\[
 \E(W_I^4\mid \mathbf{Z}_{-I})\le3+\delta^2,\qquad
 \E\{(\textstyle\sum_{i\in I} X_i^2)^2\mid \mathbf{Z}_{-I}\}\le1+\delta^2
\]
by expansion and $\sum_{i\in I}\E(X_i^4\mid \mathbf{Z}_{-I})\le\delta^2$. Redraws inside $I$ preserve $B$ and $\mathcal A$. Since $B\gtrsim\sqrt V$ there, averaging \eqref{eq:clip} gives
\[
 \Prob(|S_0-x|\le D_*,\mathcal A)
 \lesssim V^{-1/2}\left(1+\E[|W_I|D_*]
 +\sum_{i\in I}\E[|X_i|\,|\nabla_i D_*|]\right).
\]
H\"older's inequality gives $\E[|W_I|D_*]\lesssim\|R\|_2+
\|W_I\|_4\|S_0\|_4\|J\|_2/V\lesssim\eta$. The part of the redraw sum from $R$ is bounded by $C\sqrt{\mathcal D(R)}$ by Cauchy--Schwarz, since $\sum\E X_i^2\le1$. For the product use
\[
 |\nabla_i(|S_0|J)|\le |S_0|\,|\nabla_i J|+J^{(i)}|\nabla_iS_0|.
\]
Before division by $V$, Cauchy--Schwarz bounds the two resulting sums by
\[
 \left(\E[S_0^2\textstyle\sum_{i\in I}X_i^2]\mathcal D(J)\right)^{1/2},
 \qquad
 \left(\textstyle\sum_{i\in I}\E[X_i^2(J^{(i)})^2]\mathcal D(S_0)\right)^{1/2}.
\]
Both are $O(\eta V)$. For the first use $\E[S_0^2\sum X_i^2]\le\|S_0\|_4^2\|\sum X_i^2\|_2\lesssim V$. For the second, conditional on outside coins, $X_i$ uses only the old coin at $i$, which is independent of $J^{(i)}$. Also $J^{(i)}$ has the conditional law of $J$. Thus
\[
 \sum_{i\in I}\E[X_i^2(J^{(i)})^2]
 =\E\!\left[\E(J^2\mid \mathbf{Z}_{-I})\sum_{i\in I}\E(X_i^2\mid \mathbf{Z}_{-I})\right]
 =\E[1_{\mathcal A}J^2].
\]
This avoids the pointwise bound $\sum X_i^2\le1/v$, which would lose uniformity.

Adding the $O(1/V)$ cost of $\mathcal A^c$ gives an interval probability $O(\eta/\sqrt V)$ uniformly in $x$. The variance exception costs $O(G/V)=O(\eta/\sqrt V)$ in the regime considered. A crossing of $z$ by $T_M$ and $T_M^\circ$ requires the variance exception or $|S_0-z\sqrt M|\le D_*$, for either tie convention. Apply the normal bound at $x=z\sqrt M$ to prove the two rates, taking left limits for strict inequalities. With bounded $G$, consistency follows from the respective bounds on $J$ and $M\asymp V$. Equation~\eqref{eq:fitmeans} gives $\Var(S)/V\to1$ and $\|R\|_2/\sqrt V\to0$, so the fitted score has the asserted limit.
\end{proof}

\subsection{From normal cutoffs to inclusive shuffle tails}\label{supp:tails}
Write $L(t)=t,-t,|t|$ for the upper, lower, and two-sided rules, respectively, and put $a=1,1,2$ in the same order. Write $z=\Phi^{-1}(1-\alpha/a)$ and $\sigma^2=\widehat V_P$. Write $T_{\rm obs}=S/\sigma$ for the ordinary shuffle and $T_{\rm obs}=S/\sqrt{\widehat V}$ for the rescaled shuffle with the chosen design estimate. Give invalid ratios value zero and report $P=1$ if any required variance is nonpositive. Otherwise, for $W_\pi=S^\pi/\sigma$, the full probability is $P=\Prob_\pi\{L(W_\pi)\ge L(T_{\rm obs})\}$.

\begin{lemma}[Full shuffle tails]\label{lem:transfer}
For the ordinary shuffle and the rescaled shuffle with $\vh$ at fixed $p$,
\[
 \sup_{0<\alpha<1}\Prob\big(\{P\le\alpha\}\triangle\{L(T_{\rm obs})\ge z\}\big)
 \lesssim \eta/\sqrt H .
\]
For the rescaled shuffle with $\widehat V_N$ at any $p$, or $\vh$ for $p\le1/2$, the bound is $C(d_{\max},G)/\sqrt V$. At fixed $p,G$ with bounded degrees and $H\to\infty$, $\sup_t|\Prob_\pi(S^\pi/\sqrt{V_*}\le t)-\Phi(t)|\to0$ in probability.
\end{lemma}

\begin{proof}
At fixed $p$, \eqref{eq:commonenvelope} gives $\sigma^2\ge V_*/2\gtrsim H$ and $\vh\ge V/2$ except with probability $O(G/H)$ when $\eta\le\sqrt H$. For the uniform bound we need a lower bound on $\sigma^2$ valid even when $V$ is small compared with $qvH$. Put $K_*=qvH$. Take a stratum with $T_g\ge H/G$. Its count $m$, raw squared outcomes $Y_g^*$, and raw squared exposures $P_g^*$ have means $qN,qT_g,qv\sum_{i\in g}d_i^{-1}$ respectively, all at least a constant times $K_*$ for bounded $G$. Each sum has variance at most a constant times its mean by bounded local dependence of nonnegative terms bounded by one. The centering costs $U_g^2/m,L_g^2/m$ have bounded expectations by Section~\ref{supp:centering}. For $K_*$ sufficiently large, Chebyshev's and Markov's inequalities give
\[
 m\asymp qN,\quad Q_{Yg}\gtrsim qT_g,\quad Q_{Eg}\gtrsim qvN,\quad
 \sigma^2\ge Q_{Yg}Q_{Eg}/(m-1)\gtrsim K_*
\]
except with probability $O(1/K_*)$. Here $K_*\gtrsim V$ by \eqref{eq:scales}.

Fix data satisfying the relevant lower bound on $\sigma^2$. We construct a variable $W_\pi^{\mathrm{zb}}$ satisfying, for every absolutely continuous $f$, the zero-bias identity $\mathbb E_\pi[W_\pi f(W_\pi)]=\mathbb E_\pi f'(W_\pi^{\mathrm{zb}})$ and
$|W_\pi-W_\pi^{\mathrm{zb}}|\le6/\sigma$. We give the transposition argument of \citet{goldstein} directly, including strata of size two. For related bounds on stratified sums see \citet{tian}.

Use unmarked expectations within this construction for the conditional permutation and coupling variables. For a stratum sum $Y=\sum_i w_i x_{\pi(i)}$ of positive variance over $m$ controls, transpose the images of a uniform ordered pair of distinct positions $i,j$ to get $Y'$. The change $(w_i-w_j)(x_{\pi(j)}-x_{\pi(i)})$ has absolute value at most two since control centering preserves the ranges of $u$ and $E$, at most two and one, respectively. Summing over $i,j$ gives $-2mY$ since each margin sums to zero. Thus $\mathbb E[Y'-Y\mid\pi]=-\lambda Y$ with $\lambda=2/(m-1)$. This calculation also covers $m=2$, where $Y'=-Y$ and $\lambda=2$. Repeating the same transposition reverses the swap, so $(Y,Y')$ is exchangeable. Expanding the product below and conditioning on $\pi$ gives
\[
 \mathbb E[Yf(Y)]
 =\frac{1}{2\lambda}\mathbb E[(Y'-Y)(f(Y')-f(Y))],
 \qquad \mathbb E(Y'-Y)^2=2\lambda\operatorname{Var}(Y),
\]
where the second identity takes $f(y)=y$. Only $\lambda>0$ is needed. Weight the pair law by $(Y'-Y)^2/\mathbb E(Y'-Y)^2$ and interpolate uniformly between the weighted endpoints to obtain $Y^{\mathrm{zb}}$. Integrating $f'$ along this segment gives $\mathbb E[Yf(Y)]=\operatorname{Var}(Y)\mathbb E f'(Y^{\mathrm{zb}})$.

For the coupling, sample the two positions and their two images under this weighted law independently of the initial permutation. Given these four indices, the remaining bijection is uniform because the weight depends only on the indices. Force the images into place successively by swapping each required image with the one currently at its designated position. Each resulting permutation after the first step has $m$ preimages, one for each possible previous location of that image. The second step has $m-1$ preimages among the permutations satisfying the first constraint. Thus the procedure has the desired conditional law. Including the final transposition and interpolation gives $|Y^{\mathrm{zb}}-Y|\le6$. Select a stratum independently with probability $\operatorname{Var}(Y)/\sigma^2$ and make this replacement there. Strata of zero variance are never selected. Indeed, if $Y_g$ is the sum in stratum $g$, applying the single-stratum identity conditional on all other sums gives
\[
 \mathbb E_\pi[W_\pi f(W_\pi)]
 =\sum_{g:\,\operatorname{Var}_\pi(Y_g)>0}
 \frac{\operatorname{Var}_\pi(Y_g)}{\sigma^2}
 \mathbb E_\pi f'\big((S^\pi-Y_g+Y_g^{\mathrm{zb}})/\sigma\big).
\]
Here expectations include the extra draws in the coupling. This is $\mathbb E_\pi f'(W_\pi^{\mathrm{zb}})$ under the stated selection probabilities.

Put $\varepsilon=6/\sigma$ for now. By \citet[Corollary~3.1]{chenFangShao}, for $0\le z\le\varepsilon^{-1/3}$,
\[
 \Prob_\pi(W_\pi\ge z)=(1-\Phi(z))\{1+O(\varepsilon(1+z^3))\}.
\]
Reflection gives the same bound for $-W_\pi$. Taking limits from the right gives strict tails in the interior of this range. Multiplying by $1-\Phi(z)$ bounds the absolute discrepancy by $O(\varepsilon)$ there. Beyond the range use monotonicity and the normal tail at $\varepsilon^{-1/3}$, which is $O(\varepsilon)$ for small $\varepsilon$. Thus, for bounded $G$,
\begin{equation}\label{eq:shuffleuniform}
 \sup_x|\Prob_\pi(W_\pi\le x)-\Phi(x)|\lesssim K_*^{-1/2}
 \quad\text{except with probability }O(1/K_*).
\end{equation}
This assertion holds without requiring $V$ to diverge. For fixed $p,G$, Lemma~\ref{lem:normal} gives $\sigma^2/V_*\to1$ in probability. The difference between the two normal comparisons is bounded by $\sup_t|\Phi(t\sqrt{V_*}/\sigma)-\Phi(t)|\to0$ in probability by continuity on compact intervals and a tail bound.

For the uniform claims the full rescaled probability and the analytical probability differ by at most $C/\sqrt V$ on the event in \eqref{eq:shuffleuniform}, even at the observed statistic. Use left limits for inclusive upper tails, reflection for lower tails, and add disjoint tails at a positive absolute threshold. At zero the absolute tail is one. When the design estimate is invalid both probabilities equal one. Lemma~\ref{lem:normal} gives the analytical rejection probability $t+O(1/\sqrt V)$ uniformly for $0<t<1$ by the normal tail calculation and the $O(1/V)$ invalid probability. Outside the exception, the two decisions can differ only when the analytical probability falls in $(\alpha-C/\sqrt V,\alpha+C/\sqrt V]$. This costs $O(V^{-1/2})$ by the preceding bound at both endpoints, using zero for nonpositive cutoffs and one at or above one. The analytical decision agrees with the normal cutoff except possibly on the $O(1/V)$ invalid event. A union bound proves the uniform claim.

For the fixed-$p$ result the ordinary shuffle has target $F_a(\alpha,V/V_*)$. The derivative in $\alpha$ can diverge near zero, so absolute tail errors alone could lose the rate. Write $T=T_{\rm obs}$ in the remainder of this proof and use a deterministic $\varepsilon=C'/\sqrt H\ge6/\sigma$ on the fixed-$p$ event. The relative bound still applies on $[0,\varepsilon^{-1/3}]$. We can assume $\varepsilon$ is small and $\eta\le\sqrt H$ since otherwise the result follows by increasing the constant.

To translate the tail bound into a bound on rejection probabilities, first consider an upper-tail test. Take $z=\Phi^{-1}(1-\alpha)$ and $h_z=K_0\varepsilon(1+|z|^3)$ with fixed $K_0>0$. For $|z|\le\varepsilon^{-1/8}$, both endpoints $z\pm h_z$ lie within the range of the preceding estimate or its reflection. Since $(1+|z|)h_z=o(1)$ uniformly, the normal density throughout the interval is $(1+o(1))\phi(z)$. Here $\phi$ is the standard normal density. At a negative argument $y$ use $\mathbb P_\pi(W_\pi\ge y)=1-\mathbb P_\pi(-W_\pi>-y)$. The relative bound and $1-\Phi(t)\le C\phi(t)$ for $t\ge0$ therefore bound the absolute error at either endpoint by $C\varepsilon(1+|z|^3)\phi(z)$, with $C$ independent of $K_0$ once $\varepsilon$ is small enough for that $K_0$. On each half-interval the normal tail decreases by $(1+o(1))h_z\phi(z)$. Choose $K_0$ large enough that this decrease strictly exceeds the error.

Thus the inclusive upper tail at $z+h_z$ is strictly less than $\alpha$, and at $z-h_z$ it is strictly greater. For either upper-tail $p$-value, monotonicity gives on the retained assignments
\[
 \{T\ge z+h_z\}\ \subseteq\ \{P\le\alpha\}\ \subseteq\ \{T>z-h_z\}.
\]
These are pointwise inclusions with deterministic endpoints, so dependence between $T$ and its reference law presents no problem. Reflect both statistics for a lower test. For the absolute test replace $T$ by $|T|$ and use $z=\Phi^{-1}(1-\alpha/2)$. Add the two disjoint tails at positive arguments. If $z-h_z\le0$ the absolute tail there equals one, strictly larger than $\alpha$.

For all three tails the decisions can therefore differ on a retained assignment only if $|L(T)-z|\le h_z$. The normal laws in \eqref{eq:allnormal} have variances $V_D/V_*$ and one, respectively, bounded above and away from zero. When $|z|\le\varepsilon^{-1/8}$, for some $c'>0$ each puts mass at most $C h_z\exp(-c' z^2)=O(\varepsilon)$ in the interval $[z-h_z,z+h_z]$ or its reflection. This follows from the normal density bound and $|z|h_z+h_z^2=o(1)$. Apply the two versions of \eqref{eq:allnormal} at the interval endpoints and add the $O(G/H)$ exception. This proves the claimed bound in the stated range.

For $z>\varepsilon^{-1/8}$ both rejection probabilities decrease with $z$. At $z=\varepsilon^{-1/8}$ each is already $O(\eta/\sqrt H)$ by the preceding comparison and the normal tail bound. For signed tests at $z<-\varepsilon^{-1/8}$ apply the same reasoning to nonrejection at the left endpoint. In either extreme tail, disagreement is contained in the union of the two rare events. This completes the proof.
\end{proof}

\subsection{Consequences for the tests}\label{supp:consequences}
At fixed $p$ the proof of Theorem~\ref{thm:student} also covers the distance-two test with $M=V_D$ in Lemma~\ref{lem:normal}. For growing $G$, the $O(\eta/\sqrt H)$ bound absorbs the $O(G/H)$ invalid probability when $\sqrt G\le\eta\le\sqrt H$, and is automatic when $\eta>\sqrt H$.

For strata containing several degrees, Lemma~\ref{lem:normal} pairs $\widehat V_{\rm HC0}$ with $V_P$ and $\widehat V_P$ with $V_*$. The tail calculation in Theorem~\ref{thm:calibration} then gives $F_a(\alpha,V_D/V_*)$ for the full ordinary shuffle in the original units, with the same error order. HC0 retains $F_a(\alpha,V_D/V_P)$. The comparison of decisions below uses the equality of these targets within degree.

Under Theorem~\ref{thm:calibration}, compare HC0 and the full shuffle with the event $L(S_0/\sqrt{V_P})\ge z$ for $z=\Phi^{-1}(1-\alpha/a)$. Both $\widehat M=\widehat V_{\rm HC0}$ and $\widehat M=\widehat V_P$ target $V_P$. Outside an $O(H^{-1})$ exception, replacing $S_0/\sqrt{V_P}$ by $S/\sqrt{\widehat M}$ can change the decision only if $|S_0-x|\le D_*$ at the upper boundary $x=z\sqrt{V_P}$, its negative for a lower test, or either for two sides. Section~\ref{supp:normal} bounds each probability by $O(H^{-1/2})$ uniformly in $x$. The bracket in Section~\ref{supp:tails} bounds the probability of a further change from using the full shuffle by $O(H^{-1/2})$. Beyond its range, disagreement requires a rejection for large positive $z$ or a nonrejection for large negative $z$, each already bounded there. A union bound now gives Theorem~\ref{thm:calibration}'s disagreement bound.

For HC0, the ordinary shuffle, the direct corrections, and the distance-two test the proof also allows $G$ to increase with bounded degrees and fixed $p$. In the original units $\eta=\sqrt G+|\mathbb E S|/M_u$, since $\mathbb E S_0=0$. The bound $|\mathbb E R|\lesssim G$ in normalized units shows that $G=o(\sqrt H)$ suffices for vanishing error. If the internal blocks of $W$ have constant row sums and constant column sums, the centering bias vanishes as shown above and $G=o(H)$ suffices.

\clearpage
\section{Sharpness and the limits of calibration}\label{supp:sharp}

Even with fair assignments and the largest possible $H$, discreteness limits the accuracy of the direct correction.

\begin{theorem}[Sharpness at a fixed level]\label{supp:sharp-fixed}
Under the null, take $r$ disjoint edges with baselines $(0,1)$ on each, one stratum, and independent fair assignments. Then $H=n=2r$. For every fixed $0<\alpha<1$ and each prespecified upper, lower, or two-sided tail, the analytical test and the full rescaled shuffle based on $\vh$ each satisfy
\[
 \limsup_{r\to\infty}\sqrt{2r}\,
 \big|\Prob_{\mathbf{Z}}(\text{reject at level }\alpha)-\alpha\big|>0.
\]
\end{theorem}

We count ties in the reference tail, reject at $p$-values at most $\alpha$, and do not reject if a required variance estimate is nonpositive. The subsequence yielding a nonzero limit can depend on the test and level. The limiting coefficient can be very small.

For the analytical test we round a normal cutoff to an attainable sum of signs. The full shuffle requires a second calculation. We first find the cutoff in a discrete permutation distribution and then round the resulting threshold to an attainable sign sum. The main issue is whether averaging over the random control counts can eliminate these rounding effects.

\subsection{A binary matching and two rounding identities}\label{supp:rounding}

Replace each baseline $y$ by $2y-1$. This doubles each score and quadruples each variance estimate, so both tests are unchanged. All squared deviations from the population mean are now one, giving $H=2r$. Let $M$ count edges with one control, let $K$ count all controls, and let $D$ sum the signs of the controls on the $M$ single-control edges. Given the control count on each edge, these signs are independent and fair. Their sum has a law depending only on $M$, so the same description holds given $M,K$ alone.

Write $w_i$ for the outcome minus the control mean at a control and set $w_i=0$ otherwise. The adjacency matrix $A$ interchanges partners, and every degree is one. The direct estimate thus gives $4\vh=\|Aw\|^2+w^\top Aw=\sum_{\{i,j\}\text{ an edge}}(w_i+w_j)^2$.

For the signed outcomes the control mean is $D/K$, and exactly $M$ controls have exposure one. For $K\ge 2$, put $\ell=M/K$. Then
\[
 S=D(1-\ell),\qquad
 4\vh=M(1-D^2/K^2),\qquad
 \widehat V_P=\frac{M(K-M)}{K-1}(1-D^2/K^2).
\]
For the middle identity, the uncentered edge totals vanish on double-control edges. Expanding the centered squares gives $M-2D^2/K+(2K-M)D^2/K^2$, since the sum of squared control counts is $2K-M$. For the last identity, the centered sums of squares for exposure and outcome are $M(1-\ell)$ and $K(1-D^2/K^2)$, respectively.

Restrict the counts to $|M-r/2|,|K-r|\le C\sqrt{r\log r}$, where $C$ is large enough that the omitted probability is $O(r^{-3})$ by Hoeffding's inequality \citep[Theorems~2 and~4]{hoeffding}. Here $0<M<K$ and both variance estimates are positive for large $r$. The conditional probability of $|D|>C\sqrt{r\log r}$ is also $O(r^{-3})$ uniformly on these counts, increasing $C$ if needed. All expansions involving the counts below are uniform on this set unless further restrictions are given.

An edge contributes $(0,0)$, $(1,1)$ or $(0,2)$ to $(M,K)$ with respective probabilities $1/4$, $1/2$ and $1/4$. The two contributions have zero covariance. Define
\[
 X_r=\frac{2(M-r/2)}{\sqrt r},\qquad
 Y_r=\frac{K-r}{\sqrt{r/2}},\qquad
 P_r=M\bmod 2,\qquad L_r=\frac{X_r}{2}-\frac{Y_r}{2\sqrt2}.
\]
Then $(X_r,Y_r,P_r)$ converges jointly to independent standard normals $X,Y_0$ and a fair bit $P$. Indeed, the multivariate central limit theorem applies to the first $r-1$ edges. Their counts approximate the standardized counts up to $O(r^{-1/2})$, and the last edge makes $P_r$ conditionally fair given all earlier edges. Write $L=X/2-Y_0/(2\sqrt2)$. In particular,
$\sqrt r(\ell-1/2)=L_r+O(\log r/\sqrt r)$.

Let $\phi,\Phi$ denote the standard normal density and distribution function. Write $\bar\Phi=1-\Phi$ and $\psi(x)=1-2(\lceil x\rceil-x)$. This period-one function equals one at integers, has mean zero, and satisfies
\[
 \psi(x)+\psi(x+1/2)=\psi(2x).
\]
If $Z$ is standard normal, then $\theta\mapsto\E\psi(\theta+\sigma Z)$ is nonconstant for every finite $\sigma$. Indeed, the first Fourier coefficient of $\psi$ is $\int_0^1(2x-1)e^{-2\pi\mathrm i x}\,dx=\mathrm i/\pi$. Averaging a Gaussian shift multiplies this coefficient by $\exp(-2\pi^2\sigma^2)>0$. We use this fact to detect residual rounding effects after averaging over the random counts.

For $a=y/\sqrt M$ in a bounded set, the conditional sign sum has the expansion
\begin{equation}\label{eq:supp-sign-tail}
 \Prob(D\ge y\mid M,K)=\bar\Phi(a)+
 \frac{\phi(a)}{\sqrt M}\psi\big((y-M)/2\big)
 +O(\log^2 r/r).
\end{equation}
To see this, Stirling's formula gives mass $2\phi(j/\sqrt M)/\sqrt M$ times $1+O(\log^2 r/r)$ for $j$ of the correct parity with $|j|\le C'\sqrt{r\log r}$. Hoeffding's inequality and the normal tail bound handle the remaining terms for large $C'$. The first eligible point is $M+2\lceil(y-M)/2\rceil$. Integrating the density over cells of width two centered at each eligible point gives lower boundary $y-\psi((y-M)/2)$, one below that first point. This includes a point exactly at $y$ because $\psi$ equals one at integers. The summed midpoint error is $O(1/r)$ by integrability of $\phi''$. Taylor expansion at $a$ gives \eqref{eq:supp-sign-tail}.

\subsection{The analytical test}

For a fixed signed normal cutoff $z$, the analytical upper-tail event on the restricted counts is
\[
 D\ge y=\frac{z\sqrt M\,K}{\sqrt{4(K-M)^2+z^2 M}},
\]
since the standardized score is increasing in $D$. Taylor expansion gives
\begin{align*}
 y/\sqrt M &=z+2zL_r/\sqrt r+O(\log r/r),\\
 y&=z\sqrt{r/2}+zX_r/(2\sqrt2)+\sqrt2 zL_r+O(\log r/\sqrt r).
\end{align*}
In \eqref{eq:supp-sign-tail} the term linear in $L_r$ in the expansion of $\bar\Phi(y/\sqrt M)$ has mean zero up to $o(r^{-1/2})$ after truncation, by centering, bounded second moments and the probability of omitted counts.

Take $z\ne0$ and a subsequence with $z\sqrt{r/2}$ modulo two tending to $\theta$. Every such phase is attainable since the sequence is unbounded in one direction with increments tending to zero. The limiting fluctuation $zX/(2\sqrt2)+\sqrt2 zL$ has variance $11z^2/8$, so it avoids the discontinuities of the rounding function almost surely. In the rounding term $\sqrt H/\sqrt M\to2$ on the restricted counts. Averaging over the independent parity $P$ halves the coefficient and doubles the argument of $\psi$. Therefore
\[
 \sqrt H\big\{\Prob_{\mathbf{Z}}(\mathrm{upper\ rejection})-\bar\Phi(z)\big\}
 \ \longrightarrow\ 
 \phi(z)\E\psi\big(\theta+z\sqrt{11/8}\,Z\big).
\]
The right side is nonzero for some $\theta$. Symmetry gives the lower-tail result and doubles the error for the two-sided test at $z=\Phi^{-1}(1-\alpha/2)>0$. At $z=0$ the one-sided excess is $\tfrac12\Prob(D=0)+O(r^{-3})$. Since each edge contributes a difference of independent fair Bernoulli variables,
\[
 \Prob(D=0)=4^{-r}\binom{2r}r\sim(\pi r)^{-1/2}.
\]

\subsection{The full rescaled shuffle}

The $M$ exposures equal to one are assigned uniformly to $K$ controls, of whom $(K+D)/2$ have positive sign. If $Y$ counts positive controls receiving exposure one, then $S^\pi=2(Y-\mu)$, where $\mu=M/2+\ell D/2$. The rescaled upper tail compares $Y-\mu$ to $bD$ and the two-sided tail compares their absolute values, with
\[
 b=(1-\ell)\sqrt{\frac{K-M}{K-1}},\qquad
 s^2=\frac{M(K-M)}{4(K-1)},\qquad
 d_0=\frac{zs}{b}=\frac{z\sqrt M}{2(1-\ell)} .
\]
Indeed $S^\pi\sqrt{\vh/\widehat V_P}\ge S$ is equivalent to $Y-\mu\ge bD$ by cancellation of the factor $1-D^2/K^2$ in the two variances. The exact conditional variance of $Y$ is $s^2(1-D^2/K^2)$. The cell calculation below explains why $s$ is sufficiently accurate for locating the first cutoff. Here $z=\Phi^{-1}(1-\alpha/2)$ for the two-sided test and $z=\Phi^{-1}(1-\alpha)$ for the upper tail. First assume $z\ne0$.

\subsubsection*{Locating the shuffle cutoff}
Conditional on $M,K,D$ in the restricted range, the law of $Y$ is within $O(\log^2 r/r)$ in total variation of a normal $N(\mu,s^2)$ rounded to the nearest integer. Indeed its mass at integer $a$ is
\[
 \binom{M}{a}\binom{K-M}{(K+D)/2-a}\bigg/\binom{K}{(K+D)/2}.
\]
On $|a-\mu|\le C'\sqrt{r\log r}$ apply
\[
 \binom{m}{m/2+w}
 =2^m\sqrt{2/(\pi m)}\exp(-2w^2/m)
 \{1+O(\log^2 r/r)\}
\]
to each factor. Indeed the three deviations are $w_1=a-M/2$, $w_2=D/2-w_1$ and $D/2$. Each is $O(\sqrt{r\log r})$ while each corresponding $m$ is of order $r$. In the logarithmic Stirling expansion the error after the quadratic term is $O(m^{-1}+w^2/m^2+w^4/m^3)=O(\log^2 r/r)$, using symmetry about $m/2$. Completing the square gives
\[
 \frac{w_1^2}{M}+\frac{w_2^2}{K-M}-\frac{D^2}{4K}
 =\frac{K(a-\mu)^2}{M(K-M)}.
\]
Together with the three prefactors this gives a normal density with variance $M(K-M)/(4K)$. Replacing this by $s^2$ changes the density by a relative $O(\log r/r)$ in the stated range. Integrating over the unit cell instead of using its midpoint has the same relative error bound by differentiating the density twice. Summing the relative errors against the cell probabilities costs $O(\log^2 r/r)$ in total. The two tails cost $O(r^{-3})$ for $C'$ sufficiently large by Hoeffding's inequality for sampling without replacement and the normal tail bound.

To see why only a fixed-width band matters, put $t=D$ for one side and $t=|D|$ for two. Let $G(x)$ be $\bar\Phi(x)$ or $2\bar\Phi(x)$, respectively. Rounding moves a normal draw by at most $1/2$, so the shuffle $p$-value lies between
\[
 G\big((bt+1/2)/s\big)-\varepsilon_r
 \quad\text{and}\quad
 G\big((bt-1/2)/s\big)+\varepsilon_r,\qquad
 \varepsilon_r=O(\log^2 r/r).
\]
For the absolute tail, if $bt<1/2$ the upper bound exceeds one and is automatic. Here $bd_0=zs$, $G(z)=\alpha$, $b\to1/(2\sqrt2)$, and $s$ is of order $\sqrt r$. Choose a fixed $C_0$ large enough that $bC_0>1$ throughout the restricted range for large $r$. Since $G'(z)<0$ and $\varepsilon_r=o(1/s)$, the upper bound is below $\alpha$ for $t>d_0+C_0$ and the lower bound is above $\alpha$ for $t<d_0-C_0$. We can enlarge $C_0$ to contain all the bounded shifts below.

Consider first the two-sided test within this band. Ties count in the tail, so its complement contains exactly the $g$ integers in the open interval $(\mu-b|D|,\mu+b|D|)$. Their midpoint cells form an interval of length $g$ with endpoints within a bounded distance of $\mu\pm zs$. The normal density at each of these two reference endpoints is $\phi(z)/s$. Expanding the central probability at both endpoints gives the inclusive shuffle $p$-value
\[
 \alpha+\phi(z)(2zs-g)/s+O(\log^2 r/r).
\]
When $\operatorname{dist}(2zs,\mathbb Z)>r^{-1/4}$, the leading difference has magnitude at least $\phi(z)r^{-1/4}/s$, of order at least $r^{-3/4}$. This dominates the remainder. Rejection is then equivalent to $g\ge h=\lceil2zs\rceil$, hence to $b|D|>d_h(\mu)$, with $d_h(x)$ the $h$th nearest-integer distance, counting both integers in a tie. Writing $\delta=\operatorname{dist}(x,\mathbb Z)$, the ordered distances are $d_{2k+1}(x)=k+\delta$ for $k\ge0$ and $d_{2k}(x)=k-\delta$ for $k\ge1$. Substitution gives
\[
 d_h(x)-zs=-\tfrac14\psi(2zs)+(-1)^{h+1}
 \big\{\operatorname{dist}(x,\mathbb Z)-\tfrac14\big\}.
\]
For positive $D$ in the band, split into the two possible residues $j=P_r,P_r+2$ modulo four. Put
\[
 m_j=P_r/2+j/4+(\ell-1/2)d_0/2,\qquad
 e_j=\{d_h(m_j)-zs\}/b .
\]
Indeed $\mu=M/2+D/4+(\ell-1/2)D/2$. Modulo one its difference from $m_j$ is $(\ell-1/2)(D-d_0)/2=O(\sqrt{\log r/r})$ on the respective class. Since $d_h$ is 1-Lipschitz and $b$ is bounded away from zero, replacing $\mu$ by $m_j$ moves the threshold by $o(r^{-1/4})$. Thus rejection is equivalent to $D>d_0+e_j$ except possibly when $(d_0+e_j-j)/4$ is within $r^{-1/4}$ of an integer. Negative $D$ mirrors positive $D$ exactly by sign reversal. The two $m_j$ differ by $1/2$, so their distances to the nearest integer sum to $1/2$. Hence
\begin{equation}\label{eq:supp-shift-two}
 e_{P_r}+e_{P_r+2}=-\psi(2zs)/(2b).
\end{equation}

For the upper-tail test, use the same residues $j$ and values $m_j$ for signed $D$ in the band. The normal approximation to $\Prob_\pi(Y\ge k)$ is $\bar\Phi((k-1/2-\mu)/s)$ at integer $k$. If $\operatorname{dist}(m_j+zs+1/2,\mathbb Z)>r^{-1/4}$, the first integer giving probability at most $\alpha$ is $k=\lceil\mu+zs+1/2\rceil$. Indeed, replacing $m_j$ by $\mu$ modulo one changes the argument by $o(r^{-1/4})$. At $k$ and $k-1$ the normal probabilities thus straddle $\alpha$ by at least a constant times $r^{-1/4}/s$, which dominates $\varepsilon_r$. The inclusive upper tail qualifies at a real argument exactly when that argument exceeds $k-1$. For $\mu+bD$ this means
\[
 bD>k-1-\mu=zs-\tfrac12\psi(\mu+zs+1/2).
\]
Away from the first jump replacing $\mu$ by $m_j$ in the periodic term costs $O(\sqrt{\log r/r})$. This is $o(r^{-1/4})$, so outside the second exceptional neighborhood the decision again reduces to $D>d_0+e_j$. Applying the half-period identity gives
\begin{align*}
 e_j&=-\psi(m_j+zs+1/2)/(2b),\\
 e_{P_r}+e_{P_r+2}&=-\psi\big(3P_r/2+(\ell-1/2)d_0+2zs+1\big)/(2b).
\end{align*}

\subsubsection*{Averaging the two rounding errors}
Let $A_j$ be the joint event of rejection and $D\equiv j\pmod4$, also requiring $D>0$ for the two-sided test. We condition on $M,K$ alone. Each residue has conditional probability $1/2$ when $M\ge1$, since changing the last singleton sign interchanges the two residues. Away from the indicated jumps we obtain
\begin{equation}\label{eq:residue-expansion}
\begin{aligned}
 \Prob(A_j\mid M,K)
 &=\frac{\bar\Phi(z)}2+\frac{\phi(z)}{2\sqrt M}
 \left[-(d_0-z\sqrt M)-e_j+
 2\psi\left(\frac{d_0+e_j-j}4\right)\right]\\
 &\quad+O(\log^2 r/r).
\end{aligned}
\end{equation}
To see the half weight and the factor two in this formula, put $t_j=d_0+e_j$. The first included point is $a=j+4\lceil(t_j-j)/4\rceil$ when $(t_j-j)/4$ is nonintegral. As in \eqref{eq:supp-sign-tail}, the mass at each point equals twice the normal density on the original scale up to relative error $O(\log^2 r/r)$ in the central range. The points now have spacing four, so the corresponding approximation uses half the probability of each width-four midpoint cell. The lower endpoint of the first cell is
\[
 a-2=t_j-2\psi((t_j-j)/4).
\]
Integrating from this endpoint and expanding at $z$ yields \eqref{eq:residue-expansion}, since $d_0-z\sqrt M=O(\sqrt{\log r})$ and $e_j=O(1)$ uniformly on the retained counts.

At an integer argument the strict inequality moves the first included point by four. More generally, let $B_r$ be the event that either rounding argument for either residue lies within $r^{-1/4}$ of an integer. This event depends only on $M,K$. Even on $B_r$, the actual decision and the one used in \eqref{eq:residue-expansion} can disagree in the restricted range only within a fixed-width band about $d_0$. That band contains a bounded number of points, each of conditional probability $O(r^{-1/2})$. Including the discarded $D$ tails, the conditional error is therefore
\[
 O(\log^2 r/r)+O(r^{-1/2})\,1_{B_r}.
\]
It suffices to show $\Prob(B_r)=o(1)$ along the subsequences we use.

Choose a subsequence along which $z\sqrt{r/2}$ modulo four and $z\sqrt r/2$ modulo two tend to $\theta,\eta$, respectively. Every phase pair is attainable. After dividing by the two periods, the line traced with continuous time $\sqrt r$ has slope $\sqrt2$. At successive crossings of any fixed first coordinate modulo one, the second advances by $\pm\sqrt2$ modulo one. This irrational rotation visits every open interval at arbitrarily large times. Sampling the line at times $\sqrt r$ for integer $r$ preserves density since the time increments tend to zero. Taylor expansion yields the joint limits
\[
 \begin{aligned}
 \sqrt r(\ell-1/2)&\ \Longrightarrow L,&
 d_0-z\sqrt M&\ \Longrightarrow\sqrt2 zL,\\
 d_0-z\sqrt{r/2}&\ \Longrightarrow zX/(2\sqrt2)+\sqrt2 zL,&
 2zs-z\sqrt r/2&\ \Longrightarrow zY_0/(4\sqrt2).
 \end{aligned}
\]
We verify that neither rounding step places limiting mass at a jump. In the two-sided calculation the first argument $2zs$ modulo two has limiting fluctuation $zY_0/(4\sqrt2)$, which has a density since $z\ne0$. In the one-sided calculation the first argument $m_j+zs+1/2$ modulo one has a nonzero coefficient $z/(4\sqrt2)$ on $X$ conditional on $Y_0,P$. These limits also determine the limiting shifts $e_j$ since $b\to b_\infty=1/(2\sqrt2)$ and
\[
 m_j-\frac{P_r}2-\frac j4
   =\frac{(\ell-1/2)d_0}{2}\ \Longrightarrow\ \frac{zL}{2\sqrt2}.
\]
For the second jump consider $d_0+e_j-j$ modulo four conditional on $Y_0,P$ in the limit. On each interval between changes of the rounding formulas, the coefficient of $X$ in $d_0-z\sqrt{r/2}$ is $3z/(2\sqrt2)$. The coefficient in $e_j$ is $\pm z/2$ for two sides, since the distance to the nearest integer has slopes $\pm1$. It is $-z/2$ for one side, since $\psi$ has slope two between jumps. Each combined slope is nonzero. Consequently the preimages of multiples of four, together with the breakpoints, form a countable set of $X$ values and have probability zero.

The first arguments therefore converge jointly with the shifts by the continuous mapping theorem, and the second arguments have no limiting mass at their jumps. For each argument, bound the probability of its shrinking neighborhood by first taking a fixed closed neighborhood on the corresponding circle and then sending its width to zero. This gives $\Prob(B_r)=o(1)$. After multiplication by $\sqrt H$, the mean error in \eqref{eq:residue-expansion} is $O(\log^2 r/\sqrt r)+O(\Prob(B_r))=o(1)$. The smooth term $d_0-z\sqrt M$ on the restricted counts has bounded second moments by $d_0-z\sqrt M=z\sqrt M(\ell-1/2)/(1-\ell)$ and the expansion of $\ell$. It is therefore uniformly integrable.

\subsubsection*{A nonzero subsequential limit}
Sum \eqref{eq:residue-expansion} over the two residues, double for two sides, average over $M,K$, subtract $\alpha$, and multiply by $\sqrt H$. The omitted counts cost $O(\sqrt H\,r^{-3})$. Joint convergence and uniform integrability give a limit for each pair $(\theta,\eta)$. Hold $\eta$ fixed and average this limit over $\theta$ uniformly on $[0,4)$. The limiting $e_j$ depend only on $\eta,X,Y_0,P$, since $d_0$ enters $m_j$ multiplied by $(\ell-1/2)/2$. Thus $\theta$ enters only through the outer $\psi$ terms, each with coefficient $1/4$ in its argument. Each averages to zero over one period. Boundedness permits interchanging expectations and phase averages. The smooth term has mean zero because $\E L=0$. Since $\sqrt H/(2\sqrt M)\to1$, only the expected negative shift sum remains, multiplied by $\phi(z)$ for one side or $2\phi(z)$ for two. For the two-sided test \eqref{eq:supp-shift-two} gives the average
\[
 \frac{\phi(z)}{b_\infty}\E\psi\big(\eta+zY_0/(4\sqrt2)\big).
\]
For one side the argument of $\psi$ in the shift sum, modulo one, converges to $3P/2+\eta+zL/\sqrt2+zY_0/(4\sqrt2)$. Averaging over $P$ replaces $\psi(x)$ by $\{\psi(x)+\psi(x+1/2)\}/2=\psi(2x)/2$, where $x$ denotes the part independent of $P$. The resulting average is
\[
 \frac{\phi(z)}{4b_\infty}
 \E\psi\big(2\eta+\sqrt2 zL+zY_0/(2\sqrt2)\big).
\]
For each expression the first Fourier coefficient argument gives some $\eta$ at which the average is nonzero. At that $\eta$ at least one $\theta$ gives a nonzero subsequential limit. Symmetry handles the lower tail.

It remains to consider the one-sided test at $\alpha=1/2$. When $|D|\ge2$, the threshold $\mu+bD$ differs from $\mu$ by more than half a cell with a fixed margin on the restricted counts for large $r$. Rounding to an inclusive tail can move its lower cell endpoint by at most half a cell. The resulting margin from probability $1/2$ is at least a constant times $1/s$, which dominates the cell approximation error. Thus rejection occurs exactly for positive $D$ in this range. For $D=1$, $M$ is odd and the fractional part of $\mu$ tends to $3/4$. The fractional part of $\mu+b$ tends to $3/4+1/(2\sqrt2)-1\in(0,1)$. It passes the next integer with a fixed margin, so there is no tie and the upper tail qualifies. The case $D=-1$ is its reflection. At $D=0$ the law of $Y$ is symmetric with positive mass at the integer mean. The test therefore rejects for $D>0$ on the restricted set, with size
\[
 \tfrac12-\tfrac12\,4^{-r}\binom{2r}r+O(r^{-3}).
\]
This completes the proof of Theorem~\ref{supp:sharp-fixed}.

\subsection{Opposing pairs when controls are scarce}\label{supp:endpoints}

Keep the $r$ disjoint edges with baselines $(+1,-1)$ and one stratum from Section~\ref{supp:rounding}, now with independent assignments at a common probability $p=1-q$ where $q\to0$ as $r\to\infty$. For two-sided tests write $P_D,P_N$ for the $p$-values using $\vh,\widehat V_N$, respectively, and put $\operatorname{err}(P)=\sup_{0<\alpha<1}|\Prob_{\mathbf{Z}}(P\le\alpha)-\alpha|$. For either the analytical test or the full rescaled shuffle,
\[
 \operatorname{err}(P_N)\to0\ \Longleftrightarrow\ rq^2\to\infty,\qquad
 \operatorname{err}(P_D)\to0\ \Longleftrightarrow\ rq^4\to\infty .
\]
As before, $M$ counts edges with one control, $K$ counts all controls, and $D$ sums the signs on single-control edges. Write $h=(K-M)/2$ for the number of edges with two controls. If $rq^2$ is bounded along a subsequence, $\Prob(h=0)=(1-q^2)^r$ stays bounded away from zero there. Every control then has exposure one, so $S=0$ and $P_D=P_N=1$, also when no controls are observed. Since $\operatorname{err}(P)\ge\Prob(P=1)$ by taking $\alpha\uparrow1$, neither error can vanish.

Now suppose $rq^2\to\infty$. As $H=2r$, we have $qvH=2rpq^2\to\infty$. By \eqref{eq:shuffleuniform}, the conditional standardized shuffle distribution converges uniformly in probability to $\Phi$, even if $V_D$ stays bounded. This controls both inclusive tails by continuity of $\Phi$, including at a random cutoff. At a zero cutoff the absolute tail equals one. Both tests give one for an invalid design estimate, and the probability of zero shuffle variance vanishes. Thus the two $p$-values for each estimator differ by $o_{\Prob}(1)$.

Only edges with one control contribute to $S_0$, each giving a fair sign times $q$, so $V_D=2rpq^3$. Binomial variances give $h/(rq^2),K/(2rq)\to1$ in probability. Moreover,
\[
 \left(\frac{D}{\sqrt{2rpq}},\frac{h-rq^2}{\sqrt r\,q}\right)
 \ \Longrightarrow\ (G_1,G_2)
\]
for independent standard normals. The two edge contributions have covariance zero and variances $2pq$ and $q^2(1-q^2)$ before scaling. Each scaled contribution is $O((rq^2)^{-1/2})$, so the triangular-array central limit theorem applies to every fixed linear combination. With control mean $\mu=D/K$ (zero if $K=0$), we have $S=D-M\mu=2h\mu$. Since $2h/K=q(1+o_{\Prob}(1))$ when $K>0$, this gives $S/\sqrt{V_D}\Rightarrow G_1$ jointly with the second coordinate.

Here $U=X_c=K(1-\mu^2)$, and each edge with two controls adds $2(1+\mu^2)$ to $T$ and $4\mu^2$ to $W_c$. For $h>0$, $\rho=-(1-\mu^2)/(1+\mu^2)$. Since $U-pX_c=qX_c\ge qX_c\rho^2$, we obtain $\widehat V_N=vX_c(1+p\rho)$. On $h>0$ this gives
\[
 \frac{\widehat V_N}{V_D}
 =\frac{K}{2rq}(1-\mu^2)
 \left(1+\frac{2p\mu^2}{q(1+\mu^2)}\right)\ \longrightarrow\ 1
\]
in probability since $\mu^2/q=O_{\Prob}(1/(rq^2))$ and $\Prob(h=0)\to0$. Thus $P_N$ converges in law to a uniform variable. Convergence of distribution functions to a continuous limit is uniform, proving sufficiency.

For the direct estimator, $\vh=vU+p^2(W_c-T)=A_r(1-\mu^2)$ with $A_r=p(qK-2ph)$. Put $a_r=\sqrt r\,q^2$. Then
\[
 a_r(A_r/V_D-1)=\frac{K-2rq}{2\sqrt r}
     -p\,\frac{h-rq^2}{\sqrt r\,q}.
\]
The first term has variance $pq/2\to0$. Replacing $A_r$ by $\vh$ costs $O_{\Prob}((1+a_r)/(rq))=o_{\Prob}(1)$ since $\mu^2=O_{\Prob}(1/(rq))$ and $a_r A_r/V_D=a_r+O_{\Prob}(1)$. Thus $a_r(\vh/V_D-1)\Rightarrow-G_2$. If $a_r\to\infty$, consistency gives $\operatorname{err}(P_D)\to0$ as above. Otherwise a subsequence has $a_r\to a<\infty$, and $\Prob(\vh\le0)\to\Phi(-a)>0$ there. Since $\operatorname{err}(P_D)\ge\Prob(\vh\le0)$ for both references, the second equivalence follows.

For example, take $r=\lceil q^{-5/2}\rceil$. Then $rq^2\to\infty$ while $rq^4\to0$. The normalized tests are calibrated even though $V=V_D=2rpq^3\to0$ in these sign units. The sufficient condition $V\to\infty$ therefore need not be necessary.

\section{Sampled shuffles and local power}\label{supp:support}
\subsection{Monte Carlo ranks}\label{supp:mc}
Let \(P\) be either full shuffle \(p\)-value, including the probability of ties. Given the data, the number \(J\) of exceedances in \(B\) independent shuffles is binomial with parameters \(B,P\). If a variance needed for rescaling is zero or negative, we take \(P=1\) and \(J=B\), which implements the same convention. For \(k=\lfloor(B+1)\alpha\rfloor\), the rejection event \((1+J)/(B+1)\le\alpha\) is \(J<k\). It is empty when \(k=0\).

For \(1\le k\le B\), represent \(J\) by counting independent uniform draws on \([0,1]\) that are at most \(P\). Then \(J<k\) precisely when the \(k\)th order statistic \(U_{(k)}\) exceeds \(P\). Its density is \(B!t^{k-1}(1-t)^{B-k}/[(k-1)!(B-k)!]\), obtained by choosing the draw in \(dt\), the \(k-1\) smaller draws, and the \(B-k\) larger ones. Hence \(U_{(k)}\) is independent of the experiment with law \(\mathrm{Beta}(k,B+1-k)\) and mean \(k/(B+1)\). This proves
\[
 \Prob(P_B\le\alpha)=\int_0^1\Prob_{\mathbf{Z}}(P<t)\,d\Prob_{U_{(k)}}(t).
\]
For \(0<t<1\) take levels increasing to \(t\). Continuity of the limiting comparison functions gives the same bounds for strict tails in Theorems~\ref{thm:calibration}--\ref{thm:uniform} and Section~\ref{supp:consequences}. For \(1\le k\le B\) and fixed \(p\), integration gives the following bounds with constants independent of \(B,\alpha\).
\[
 \Prob(P_{B,\rm ord}\le\alpha)=\E F_a(U_{(k)},V_D/V_*)+O(H^{-1/2}),\qquad
 \Prob(P_{B,\rm rescaled}\le\alpha)=k/(B+1)+O(H^{-1/2}).
\]
Here $V_*=qv\sum_g (n_g^{-1}\sum_{i\in g}d_i^{-1})\sum_{i\in g}u_i^2$ is evaluated in the same units as $V_D$. For the variance rules in Theorem~\ref{thm:uniform} the second error is also \(O(V^{-1/2})\) uniformly in \(p\). The first comparison gives no bound on disagreement with HC0.

In the three-pair example of Section~\ref{sec:twotests}, the two single controls can both have outcome $+1$ or both have outcome $-1$. There are three choices for the pair with two controls, hence six such assignments out of 64. Up to sign the centered control outcomes are $1/2,-3/2,1/2,1/2$ with exposures $0,0,1,1$. Thus $|S^\pi|=|S|=1$ and $\widehat V_P=1$. Here $X_c=U=3$, $f^\top Af=-3/2$, $T=5/2$, and $\rho=-3/5$, giving $\vh=3/8$ and $\widehat V_N=21/40$. Both full rescaled tails are empty and the sampled value is $1/(B+1)$. For $B\ge19$ these cases alone give a rejection probability of at least $6/64$ at the 5\% level for both full and sampled two-sided rescaled tests with either estimator.

\subsection{Local power for a shrinking exposure effect}\label{supp:power}
We prove Proposition~\ref{prop:local} for both variance estimates at fixed \(p\), using the original outcome units. Treated outcomes remain unrestricted. Under control, the common exposure slope \(h/\sqrt n\) gives a mean squared slope of \(h^2/n\to0\). Thus the fixed separation condition in \href{https://arxiv.org/pdf/2605.09726v2\#page=12}{Gao et al. (2026, preprint, Theorem~4.2)} fails here. Subscripts $0,h$ denote fitted quantities without and with the effect. Write $S^{(0)}$ for the fitted baseline score to distinguish it from the fixed-mean $S_0$. Centering $y_i+hE_i/\sqrt n$ among controls adds $hx_i/\sqrt n$ to $w_i$, giving
\[
 S^{(h)}=S^{(0)}+hQ_E/\sqrt n,\qquad
 Q_E=\sum_g\left[\sum_{i\in g} C_i(E_i-p)^2-\frac{L_g^2}{m_g}\right],
 \quad L_g=\sum_{i\in g}C_i(E_i-p),
\]
where \(0/0=0\) in the sum. The inner sum for stratum \(g\) has expectation \(qv\sum_{i\in g}d_i^{-1}\) by independence of own assignment and exposure. Its variance is \(O(n_g)\) since each bounded term is independent of all but \(O(1)\) others. Section~\ref{supp:centering} gives \(\E(L_g^2/m_g)=O(1)\). Thus \(\E|Q_E-qv\sum_i d_i^{-1}|=O(\sum_g\sqrt{n_g}+G)=O(\sqrt{Gn}+G)\), proving \(Q_E/n\to qv\ell\) in probability.

The bounded baselines and positive lower bound on average within-stratum variation give \(H\asymp n\). The baseline entries \(r_i=C_iw_i/q\) are bounded. Under the exposure effect their changes satisfy \(|(\Delta r)_i|\le |h|/(q\sqrt n)\). Since \(1\le d_i\le d_{\max}\), \(K^\circ=K-p\operatorname{diag}(K_{ii})\) has uniformly bounded absolute row sums. Summing over rows gives \(2(\Delta r)^\top K^\circ r+(\Delta r)^\top K^\circ(\Delta r)=O(\sqrt n)\). Lemma~\ref{lem:normal} therefore gives \(\widehat V_{D,h}/n\to s^2\) in probability. 
For normalization, write $X_c,U,T,W_c$ for the fitted baseline quantities. In the original units $X\asymp n$ because $1\le d_i\le d_{\max}$ and the mean squared deviation is bounded above and away from zero. Section~\ref{supp:roots} gives $\sqrt T=q\sqrt X+O_{\Prob}(M_u)$, hence $T$ is bounded below by a positive multiple of $n$ with probability tending to one. The perturbation of $f$ has norm at most $|h|$, while the baseline norm is $O(\sqrt n)$. The operator bounds in Section~\ref{supp:roots} and subtraction of squares therefore give changes $O(\sqrt n)$ in all four quantities. Consequently, for some $c>0$, the event $\{T\ge cn,\ T_h\ge T/2\}$ has probability tending to one. On this event both edge ratios have positive denominators and
\[
 |\rho_h-\rho_0|\le (|W_{c,h}-W_c|+2|T_h-T|)/T_h=O_{\Prob}(n^{-1/2})
\]
since $W_c\le2T$. Bounded ratios and $X_c=O(n)$ give a change $O_{\Prob}(\sqrt n)$ in both arguments of the maximum and in the last term of the normalized estimator. Lemma~\ref{lem:normal} now gives $\widehat V_{N,h}/n\to s^2$ as well. Write $\widehat V_h$ for either estimate. The baseline limit \(S^{(0)}/\sqrt{V_D}\Rightarrow N(0,1)\) and the score identity now give
\[
 \frac{S^{(h)}}{\sqrt{\widehat V_h}}\Rightarrow N(\lambda,1),
 \qquad \lambda=hqv\ell/s,
\]
since the probability of a nonpositive estimate vanishes.

For both schedules use the same permutation within each stratum. By the conditional variance calculation in the article,
\[
 B^\pi=S^{(h),\pi}-S^{(0),\pi}
 =\frac h{\sqrt n}\sum_{i:C_i=1} x_i x_{\pi(i)},\qquad \E_\pi B^\pi=0,
\]
\[
 \Var_\pi(B^\pi)=\frac{h^2}{n}\sum_{g:m_g\ge2}\frac{Q_{Eg}^2}{m_g-1}\le2h^2 .
\]
Indeed \(Q_{Eg}\le m_g\) and \(m_g/(m_g-1)\le2\). The two shuffle standard deviations differ by at most \(\sqrt2|h|\) by the triangle inequality. Lemma~\ref{lem:normal} gives \(\widehat V_{P,0}/V_P\to1\) in probability and \(V_P\asymp n\). Hence \(\widehat V_{P,h}/V_P\to1\) as well. For any \(\epsilon>0\), the conditional distribution function of \(S^{(h),\pi}/\sqrt{V_P}\) is bounded by the baseline distribution functions at arguments shifted by \(\pm\epsilon\), with additive errors of at most \(2h^2/(\epsilon^2 V_P)\) by Chebyshev's inequality. Use Lemma~\ref{lem:transfer}, then send \(\epsilon\downarrow0\). The convergence to \(\Phi\) is uniform. Changing to the new shuffle standard deviation preserves this convergence since \(\sup_t|\Phi(ct)-\Phi(t)|\to0\) as \(c\to1\), by continuity on compact sets and a tail bound outside them.

Continuity gives the same conclusion for strict tails by left limits, so the full rescaled and analytical \(p\)-values differ by \(o_{\Prob}(1)\), including at data-dependent thresholds. For either procedure the limiting rejection probability is
\[
 \pi_h(t)=
 \begin{cases}
  \Phi(z_t+\lambda),&\text{upper tail},\\
  \Phi(z_t-\lambda),&\text{lower tail},\\
  \Phi(z_{t/2}+\lambda)+\Phi(z_{t/2}-\lambda),&\text{two sides},
 \end{cases}
 \qquad z_t=\Phi^{-1}(t).
\]
This follows by integrating the shifted normal law, which has no mass at the cutoffs. For fixed \(B\) the Monte Carlo limit is zero when \(k=0\) and \(\E\pi_h(U_{(k)})\) otherwise, by Section~\ref{supp:mc} and bounded convergence. If \(B\to\infty\) at a fixed interior level, \(\E U_{(k)}\to\alpha\) and \(\Var(U_{(k)})\le1/[4(B+2)]\). Bounding \(\Prob(P<U_{(k)})\) by the rejection probabilities at \(\alpha\pm\epsilon\) with error at most \(\Prob(|U_{(k)}-\alpha|>\epsilon)\) gives the full limit by continuity.

\section{Calculations for the examples}\label{supp:applications}

\subsection{Briefings in Vietnam}\label{supp:vnbench}

For the two-sided speech test, suppose $a$ of the $m>0$ controls in a degree group spoke in favor of labor interests. The group's score is the sum of the speakers' exposures minus $a$ times the group mean exposure. A uniform shuffle assigns the speakers each subset of $a$ positions with probability $1/\binom ma$, since $a!(m-a)!$ permutations realize it. On this roster $t_i=2520E_i$ is integral. The coefficient of $x^az^j$ in $\prod_i(1+xz^{t_i})$ over the group counts subsets of sum $j$. Divide by $\binom ma$, convert $j$ to $j/2520$, and subtract the fixed centering term. Convolution across groups gives 9,793 distinct scores. With $S=-3141/18200$, summing the mass where $(S^\pi)^2\vh\ge S^2\widehat V_P$ gives $0.8560264$ to seven decimals. This calculation evaluates the entire shuffle distribution. Its calibration under assignment is approximate.

For the vote-share replay in Table~\ref{tab:vnsize}, each of 10,000 independent fair assignments determines a new set of controls. Refit the degree means, then use the same 999 independent shuffles for both permutation tests. Include ties, add one to the exceedance count, and divide by 1,000. Counting or discarding all comparisons within $10^{-12}\max(1,|S|)$ of the threshold on the score scale left the reported decisions unchanged. The intervals invert the two binomial tails at $.025$ each.

To cluster by province, let $G_c$ count provinces with controls, $m$ count controls, and $k$ count the represented degree intercepts plus the slope. For each province $c$, sum $x_i(w_i-\widehat\beta x_i)$ over its controls to obtain $A_c$. The CR1 standard error \citep{cameronmiller} is
\[
 Q_E^{-1}\sqrt{\frac{G_c(m-1)}{(G_c-1)(m-k)}\sum_c A_c^2}.
\]
Compare the slope divided by this standard error to $t_{G_c-1}$. Undefined fits or standard errors and nonpositive standard errors preclude rejection. The distance-two test compares $S/\sqrt{\widehat V_2}$ to a standard normal variable. With $\psi_i=C_iw_i(E_i-1/2)$, its variance estimate is
\[
 \widehat V_2=\sum_{i,j:\,\operatorname{dist}(i,j)\le2}\psi_i\psi_j
             =\sum_c (E_c-1/2)^2\left(\sum_{i\in c:\,C_i=1}w_i\right)^2,
\]
where only provinces with controls contribute. The sum includes squares and both orders of each distinct pair. The equality holds because all controls in a province share exposure $E_c$ and the provinces are disjoint cliques.

For a separate power comparison, we added $\delta E_i$ to each control's vote share standardized over the roster. We used upper tails because the simulated effect is positive. Two randomization tests use 799 redraws each. For both, calculate exposures on the full graph and center within degree among the controls included in each comparison.

In the pairwise test of \href{https://arxiv.org/abs/2409.09243v3}{Zhong (2025, preprint, Definition~8 and Algorithm~1)}, score each independent redraw and the observed assignment on their common controls. Count the redraws scoring at least as high as the observed assignment and add one. The pairwise rule uses half the nominal level, so reject if this count is at most $800(0.05/2)=20$. Under the null any of the 800 exchangeable assignments could be the observed one. Each pair contributes at least one count between the two directions since the common control outcomes are fixed. If $k>0$ assignments qualify, their mutual comparisons, including themselves, give $k(k+1)/2\le20k$. Thus the rejection probability is at most $39/800$.

For the focal test, pair consecutive delegates by ID within province, giving 144 pairs. Select one control uniformly from each pair containing controls and condition on the selection, including empty pairs. The probability of selecting a given member with a treated partner is $1/4$, and with a control partner it is $1/8$. Thus the partner is treated with conditional probability $2/3$. Pairs remain independent because assignment and selection factor by pair. Empty pairs have two treated members and unpaired delegates keep independent fair coins. Under the null, selected outcomes are fixed. The observed score and the 799 conditional redraw scores are exchangeable. Reject if the inclusive upper rank is at most 40. At most 40 scores qualify, since ties receive their last rank. This gives level at most 5\%. Both implementations count differences down to $-10^{-10}$ as ties, which can only enlarge the counts in exact arithmetic.

To compare power at similar null rejection rates, negate both randomization counts so that larger values favor rejection. For each method use the 600th largest statistic in 12,000 independent null draws as a cutoff. If $g$ exceed it and $e$ equal it, reject ties with probability $(600-g)/e$. This gives 5\% rejection on the training sample after averaging over ties. It requires the full baseline schedule and loses the randomization guarantees.

\begin{table}[htbp]\centering
\caption{Upper-tail rejection percentages on 10,000 fresh Vietnam assignments. Parentheses give Monte Carlo standard errors in percentage points. The two cutoff rules use the same evaluation draws.}\label{tab:vnbench}
\begin{tabular}{@{}lrrrr@{}}\toprule
&\multicolumn{2}{c}{Nominal 5\%}&\multicolumn{2}{c}{Simulation cutoffs}\\
\cmidrule(lr){2-3}\cmidrule(lr){4-5}
Test & Null & $\delta=1$ & Null & $\delta=1$\\\midrule
Direct analytical & 5.3 (.22)&61.8 (.49)&5.4 (.30)&62.0 (.97)\\
Distance-two & 6.0 (.24)&62.3 (.48)&5.4 (.29)&60.1 (.95)\\
Pairwise & 0.2 (.04)&18.1 (.39)&5.4 (.28)&64.4 (.80)\\
Focal & 5.1 (.22)&42.0 (.49)&5.1 (.32)&42.1 (.96)\\\bottomrule
\end{tabular}
\end{table}

For the nominal cutoffs in Table~\ref{tab:vnbench}, divide the sample standard deviation of the decisions by $\sqrt{10{,}000}$ and multiply by 100 to obtain standard errors in percentage points. For the simulation cutoffs, average over ties and take the standard deviation of percentages across 500 bootstrap replicates. Resample training and evaluation draws separately, keeping methods together and refitting cutoffs. The pairwise test rarely rejected under the null at its nominal cutoff. It overtook the direct test in power after calibration on this schedule.

\subsection{Social learning}\label{supp:social}

Fix all recipient signals and sender magnitudes. Game~13 has no control recipient, so its four sender signs have zero weight and integrate out. In game order $1,4,7,10,16,19$, the numbers of nonzero senders and sums of centered control adjustments are
\[
 (d_c)=(4,4,3,4,4,3),\qquad
 (U_c)=(212/9,-256/3,-45/2,266/3,-242/9,45/2).
\]
Room \(c\) contributes \(U_c^2/(4d_c)\) to the conditional null variance of the score. The share from games 4 and 10 is therefore
\[
 \frac{[(-256/3)^2+(266/3)^2]/16}{\sum_c U_c^2/(4d_c)}
 \approx 0.8521.
\]
Each count profile $b$ represents $\prod_c\binom{d_c}{b_c}$ of $2^{22}$ equally likely assignments. Sum these multiplicities for $|S(b)|\ge |S_{\rm obs}|$, with $S(b)=\sum_c U_c(b_c/d_c-1/2)$, and divide by $2^{22}$. Ordering profiles by decreasing absolute score, the inclusive tail is the cumulative mass through the entire tie group. Thus the total probability of tails at most $\alpha$ is at most $\alpha$.

To calculate the distance-two variance estimate let $\Delta_c=U_c(B_c/d_c-1/2)$. Then $\widehat V_2=\sum_c\Delta_c^2$. Independence and $\E\Delta_c=0$ give $\E\widehat V_2=\sum_c U_c^2/(4d_c)=\vh$. For the fourth moment, $2B_c-d_c$ is a sum of $d_c$ independent fair signs. In the fourth power only single-index fourth powers and paired squares survive, giving $d_c+6\binom{d_c}{2}=3d_c^2-2d_c$. Subtracting the squared second moments yields
\[
 \Var(\widehat V_2)=\sum_c\frac{U_c^4(d_c-1)}{8d_c^3},
 \qquad \operatorname{sd}(\widehat V_2)\approx826.11 .
\]
The two rooms with three senders have nonzero $U_c$ and cannot have $B_c/d_c=1/2$. Thus $\widehat V_2>0$ on every profile. The distance-two test rejects on 17,354 of the $2^{22}$ equally likely assignments.

For Table~\ref{tab:social}, repeat each test at each profile and sum the multiplicities of rejections. Within each recipient degree, enumerate permutations of the room labels on controls. Each distinct labeling is equally likely because permuting slots within each room accounts for the same product of factorials. Combine equal exposures with their multiplicities and convolve the two degree distributions. Use the squared rescaled comparison in Section~\ref{supp:vnbench} with rational arithmetic. If either variance needed for rescaling is zero, the rescaled test does not reject. The rescaled tail is empty on 388 profiles of total multiplicity 14,972.

For the normal cutoff, put $a=384145882069412/10^{14}$ and $b=a+10^{-14}$. We verify $a<\Phi^{-1}(.975)^2<b$ by integrating the exponential series,
\[
 \Phi(\sqrt x)-\tfrac12=\sqrt{x/(2\pi)}
 \sum_{j\ge0}\frac{(-x/2)^j}{j!(2j+1)} .
\]
At both endpoints successive absolute terms have ratio $x(2j+1)/[2(j+1)(2j+3)]<1$. Use terms through $j=30$ at $a$ for an upper bound and through $j=31$ at $b$ for a lower bound. Bound $\pi=16\arctan(1/5)-4\arctan(1/239)$ using alternating sums through $j=19,20$ for each arctangent. Indeed, for $\theta=\arctan(1/5)$, $4\theta<4/5<\pi/2$ and $\tan(4\theta)=120/119$, so $\tan(4\theta-\pi/4)=1/239$. Squaring the positive bounds puts the integral below $19/40$ at $a$ and above it at $b$, as verified by exact arithmetic in \texttt{code/normal\_cutoff.R}. For each of $\vh$ and $\widehat V_2$, comparing $S^2$ with either endpoint times the estimate gives identical decisions on every profile.

\subsection{Opposing outcomes on disjoint pairs}\label{supp:stability}

For $r=300$ pairs with outcomes $(+1,-1)$ and $p=3/4$, let $m$ pairs have one control and $h$ pairs have two. Write $d$ for the sum of outcomes among the single controls and $K=m+2h$. Choose the two sets of pairs and then the $(m+d)/2$ positive single controls. The state probability is
\[
 \binom rm\binom{r-m}h\binom m{(m+d)/2}\frac{3^{2r-K}}{4^{2r}}.
\]
Here $m,h\ge0$, $m+h\le r$ and $d=-m,-m+2,\ldots,m$. If $h=0$ the score vanishes. Otherwise the control mean is $\mu=d/K$, and only single controls have exposure one. Thus $S=d-m\mu=2h\mu$. Each double control pair contributes $-2(1-\mu^2)$ to the edge cross-product and $2(1+\mu^2)$ to its normalizing sum. With $X_c=K(1-\mu^2)$ and $U=X_c$ this gives
\[
 \vh=p(qK-2ph)(1-\mu^2),\qquad
 \widehat V_N=pqX_c\left(1-p\frac{1-\mu^2}{1+\mu^2}\right).
\]
Sum the probabilities where the estimate is positive and $S^2$ reaches the estimate times the squared cutoff. The direct estimate is exactly zero when $K=6h$ at $p=3/4$. The script \texttt{code/opposite\_exact.R} checks that the two bounds in Section~\ref{supp:social} give identical decisions on all retained states. Subtracting retained integer weights from $4^{2r}$ and dividing by that total bounds omitted mass by $10^{-15}$. Including none or all of this mass gives the same rounded two-sided rejection rates, 9.97\% for the direct estimate and 4.37\% for normalization.

\section{Comparing variance estimates}\label{supp:compare}

We compare the four normal tests in Section~\ref{sec:compare} at a two-sided 5\% level. Each case fixes the graph, the binary baseline vector, the strata, and the treatment probability before drawing assignments. The four methods and both outcome schedules share 40,000 evaluation assignments per case. Cases 1--4 revisit selected settings from the broader simulation study with normalization added. Each percentage averages over assignments on one fixed graph and baseline arrangement.

\subsection{Designs and null rejection}

Cases 1--4 are the first four rows of article Table~\ref{tab:methods} in order. Case 7 is its last row. In a random ordering we fix one permutation of the vertices. In a clustered ordering we visit vertices in breadth-first order, starting a new component at the first unvisited vertex when necessary. Set the first 10\% of the ordering to one and the rest to zero, except as specified below. Thus on the clustered cliques the ones fill entire cliques. The replication files record the graphs and both orderings.

Cases 5--7 change only the assignment probability in case 2. Cases 8 and 9 divide the same 600 vertices by consecutive labels into 10 or 30 equal strata before assignment. Case 10 uses 300 disjoint pairs, each with baselines zero and one. Cases 11 and 12 use 20 cliques of six, with 12 and 6 clustered ones, respectively. Only cases 8 and 9 use multiple strata.

\begin{table}[!htbp]\centering
\caption{Null rejection percentages for the remaining cases. Each row uses 40,000 assignments. Monte Carlo standard errors are at most 0.25 percentage points.}\label{tab:other}
\setlength{\tabcolsep}{5pt}
\begin{tabular}{@{}rlcrrrr@{}}\toprule
Case & Design & \(p\) & HC0 & Direct & Normalized & Distance-two\\\midrule
5 & 4-regular & \(1/4\) & 16.75 & 5.39 & 5.39 & 2.88\\
6 & 4-regular & \(3/4\) & 13.63 & 4.67 & 4.72 & 4.30\\
8 & 4-regular, \(G=10\) & \(1/2\) & 15.26 & 5.08 & 5.04 & 3.46\\
9 & 4-regular, \(G=30\) & \(1/2\) & 16.17 & 5.04 & 5.04 & 3.57\\
10 & Opposing pairs & \(3/4\) & 0.01 & 10.03 & 4.35 & 4.70\\
11 & Cliques, 12 ones & \(1/2\) & 35.42 & 6.92 & 5.36 & 1.74\\
12 & Cliques, 6 ones & \(7/8\) & 4.02 & 0.41 & 0.81 & 0.80\\
\bottomrule\end{tabular}
\end{table}

Table~\ref{tab:other} includes a Monte Carlo check of the enumeration in Section~\ref{supp:stability} (case 10). The affine change from \((-1,1)\) to \((0,1)\) leaves every standardized score unchanged. The direct and normalized rates differ from the enumerated rates by less than one Monte Carlo standard error each.

A nonpositive estimate counts as a nonrejection. In cases 7, 11, and 12, respectively, 11, 12, and 17,986 assignments had no within-stratum variation in control outcomes. All four estimates then vanished. This never occurred in the other cases. Beyond these common failures, HC0 failed on another 719 assignments in case 12 and the direct estimate on 1,447 in case 10. The distance-two counts were 1, 4, 9, and 1 in cases 2, 6, 7, and 9, respectively. There were no other failures. Thus in case 12 even normalization could not help on 44.97\% of draws.

\subsection{Power at nominal and simulated cutoffs}

For each control we replace \(y_i\) by \(y_i+4E_i/\sqrt n\), a real-valued outcome. The fitted score increases by \(4Q_E/\sqrt n\). The HC0 regression residuals are unchanged because the added term lies in the fitted exposure column. The other three estimates use the new centered outcomes.

To separate power from differences in null rejection, draw 39,999 independent pilot assignments under the null in each case. Pair each absolute standardized statistic with an independent uniform tie breaker, using the same tie breaker across methods on an assignment. Give invalid statistics value \(-1\). For each method, reject when the evaluation pair exceeds the 2,000th largest pilot pair in lexicographic order. All realized pilot thresholds were nonnegative. With the pilot and a fresh null draw exchangeable, the rank of that draw among 40,000 is uniform before conditioning on the pilot. The unrestricted rank rule therefore rejects with unconditional probability \(2{,}000/40{,}000=0.05\). If the pilot cutoff were invalid, randomized ranks could reject some invalid draws. This did not occur here. Across the realized pilots and methods the evaluation null rates ranged from 4.68\% to 5.24\%. This comparison requires the full baseline schedule.

\begin{table}[!htbp]\centering
\caption{Power in percent on 40,000 evaluation assignments per case. D and N use the direct and normalized estimates. Dist.~2 uses distance-two products. Unmarked placements on the regular graph and cliques are clustered.}\label{tab:compower}
\setlength{\tabcolsep}{4pt}
\begin{tabular}{@{}lrrrrrrrr@{}}\toprule
&\multicolumn{4}{c}{Normal cutoff}&\multicolumn{4}{c}{Simulated cutoff}\\
\cmidrule(lr){2-5}\cmidrule(lr){6-9}
Case & HC0 & D & N & Dist.~2 & HC0 & D & N & Dist.~2\\\midrule
1. Regular, random & 65.43 & 63.10 & 63.09 & 60.65 & 64.03 & 63.29 & 63.29 & 61.59\\
2. Regular & 63.35 & 43.39 & 43.31 & 45.85 & 45.89 & 43.54 & 43.53 & 50.49\\
3. Cliques, random & 56.35 & 54.71 & 54.69 & 53.59 & 55.92 & 54.53 & 54.51 & 53.59\\
4. Cliques & 58.39 & 23.92 & 23.51 & 30.65 & 30.15 & 23.22 & 23.15 & 24.74\\
\addlinespace[3pt]
5. Regular, \(p=1/4\) & 65.87 & 43.15 & 43.15 & 44.71 & 44.05 & 42.38 & 42.44 & 51.31\\
6. Regular, \(p=3/4\) & 42.57 & 24.38 & 23.36 & 29.07 & 29.43 & 25.29 & 24.12 & 30.35\\
7. Regular, \(p=7/8\) & 34.16 & 13.81 & 9.56 & 18.31 & 22.91 & 17.54 & 14.34 & 18.33\\
\addlinespace[3pt]
8. Regular, \(G=10\) & 63.02 & 42.80 & 42.72 & 45.04 & 44.99 & 42.92 & 42.87 & 49.29\\
9. Regular, \(G=30\) & 61.92 & 40.49 & 40.42 & 42.78 & 42.48 & 40.14 & 40.15 & 46.87\\
\addlinespace[3pt]
10. Pairs & 31.37 & 82.18 & 87.47 & 87.65 & 92.42 & 61.60 & 89.01 & 88.32\\
11. Cliques, 12 ones & 67.15 & 26.46 & 25.56 & 29.99 & 52.41 & 23.39 & 24.99 & 39.99\\
12. Cliques, 6 ones & 17.62 & 24.60 & 22.75 & 28.51 & 29.61 & 57.12 & 62.25 & 52.02\\
\bottomrule\end{tabular}
\end{table}

To calculate a Monte Carlo standard error for a rate in Table~\ref{tab:compower} or a paired difference, divide the sample standard deviation of the indicator or indicator difference by 200. Individual power standard errors are at most 0.25 percentage points. With simulated cutoffs, direct minus distance-two power was \(1.70\) and \(-6.96\) points in cases 1 and 2, with paired standard errors \(0.15\) and \(0.16\). These errors condition on the pilot and exclude cutoff estimation. The code treats variances at most \(10^{-12}\) as zero and rounds absolute statistics to nine decimal places before comparison. The replication files supply all unrounded rates and standard errors.


\begin{thebibliography}{99}
\raggedright\urlstyle{same}
\interlinepenalty=10000
\bibitem[Malesky et al.(2023)]{malesky} Malesky E.J., Todd J.D., Tran A. Can elections motivate responsiveness in a single-party regime? Experimental evidence from Vietnam. Am. Polit. Sci. Rev. 2023;117(2): 497--517. Available from: \url{https://doi.org/10.1017/S0003055422000879}
\bibitem[Hu et al.(2022)]{huliwager} Hu Y., Li S., Wager S. Average direct and indirect causal effects under interference. Biometrika. 2022;109(4): 1165--1172. Available from: \url{https://doi.org/10.1093/biomet/asac008}
\bibitem[Lu et al.(2026)]{luliliu} Lu X., Li H., Liu H. Causal inference under uniformly bounded neighbourhood interference. J. R. Stat. Soc. Ser. B. Stat. Methodol. 2026. Advance article qkag077. Available from: \url{https://doi.org/10.1093/jrsssb/qkag077}
\bibitem[Athey et al.(2018)]{athey} Athey S., Eckles D., Imbens G.W. Exact \(p\)-values for network interference. J. Amer. Statist. Assoc. 2018;113(521): 230--240. Available from: \url{https://doi.org/10.1080/01621459.2016.1241178}
\bibitem[Aronow(2012)]{aronow} Aronow P.M. A general method for detecting interference between units in randomized experiments. Sociol. Methods Res. 2012;41(1): 3--16. Available from: \url{https://doi.org/10.1177/0049124112437535}
\bibitem[Basse et al.(2019)]{basse} Basse G.W., Feller A., Toulis P. Randomization tests of causal effects under interference. Biometrika. 2019;106(2): 487--494. Available from: \url{https://doi.org/10.1093/biomet/asy072}
\bibitem[Puelz et al.(2022)]{puelz} Puelz D., Basse G., Feller A., Toulis P. A graph-theoretic approach to randomization tests of causal effects under general interference. J. R. Stat. Soc. Ser. B. Stat. Methodol. 2022;84(1): 174--204. Available from: \url{https://doi.org/10.1111/rssb.12478}
\bibitem[Hoshino and Yanagi(2026)]{hoshino} Hoshino T., Yanagi T. Conditional randomization tests for the specification of interference structure. J. Appl. Econometrics. 2026;41(6): 791--805. Available from: \url{https://doi.org/10.1002/jae.70076}
\bibitem[Zhang and Zhao(2025)]{zhangzhao} Zhang Y., Zhao Q. Multiple conditional randomization tests for lagged and spillover treatment effects. Biometrika. 2025;112(1): asae042. Available from: \url{https://doi.org/10.1093/biomet/asae042}
\bibitem[Borusyak and Hull(2023)]{borusyak} Borusyak K., Hull P. Nonrandom exposure to exogenous shocks. Econometrica. 2023;91(6): 2155--2185. Available from: \url{https://doi.org/10.3982/ECTA19367}
\bibitem[Alzubaidi and Higgins(2024)]{alzubaidi} Alzubaidi S.H., Higgins M.J. Detecting treatment interference under \(K\)-nearest-neighbors interference. J. Causal Inference. 2024;12(1): 20230029. Available from: \url{https://doi.org/10.1515/jci-2023-0029}
\bibitem[White(1980)]{white} White H. A heteroskedasticity-consistent covariance matrix estimator and a direct test for heteroskedasticity. Econometrica. 1980;48(4): 817--838. Available from: \url{https://doi.org/10.2307/1912934}
\bibitem[Aronow and Samii(2017)]{aronowsamii} Aronow P.M., Samii C. Estimating average causal effects under general interference, with application to a social network experiment. Ann. Appl. Stat. 2017;11(4): 1912--1947. Available from: \url{https://doi.org/10.1214/16-AOAS1005}
\bibitem[Basse et al.(2024)]{bassegroup} Basse G., Ding P., Feller A., Toulis P. Randomization tests for peer effects in group formation experiments. Econometrica. 2024;92(2): 567--590. Available from: \url{https://doi.org/10.3982/ECTA20134}
\bibitem[Ad\~ao et al.(2019)]{adao} Ad\~ao R., Koles\'ar M., Morales E. Shift-share designs: theory and inference. Q. J. Econ. 2019;134(4): 1949--2010. Available from: \url{https://doi.org/10.1093/qje/qjz025}
\bibitem[Li and Wager(2022)]{liwager} Li S., Wager S. Random graph asymptotics for treatment effect estimation under network interference. Ann. Statist. 2022;50(4): 2334--2358. Available from: \url{https://doi.org/10.1214/22-AOS2191}
\bibitem[DiCiccio and Romano(2017)]{diciccio} DiCiccio C.J., Romano J.P. Robust permutation tests for correlation and regression coefficients. J. Amer. Statist. Assoc. 2017;112(519): 1211--1220. Available from: \url{https://doi.org/10.1080/01621459.2016.1202117}
\bibitem[Romano and Tirlea(2027)]{romanotirlea} Romano J.P., Tirlea M.A. Least squares-based permutation tests in time series. J. Statist. Plann. Inference. 2027;247: 106465. Available from: \url{https://doi.org/10.1016/j.jspi.2026.106465}
\bibitem[Harshaw et al.(2026)]{harshawvariance} Harshaw C., Middleton J., S\"avje F. Optimized variance estimation under interference and complex experimental designs. J. Amer. Statist. Assoc. 2026. Advance online publication. Available from: \url{https://doi.org/10.1080/01621459.2026.2627027}
\bibitem[Leung(2022)]{leung} Leung M.P. Causal inference under approximate neighborhood interference. Econometrica. 2022;90(1): 267--293. Available from: \url{https://doi.org/10.3982/ECTA17841}
\bibitem[Gao and Ding(2025)]{gaoding} Gao M., Ding P. Causal inference in network experiments: regression-based analysis and design-based properties. J. Econometrics. 2025;252(Pt A): 106119. Available from: \url{https://doi.org/10.1016/j.jeconom.2025.106119}
\bibitem[Phipson and Smyth(2010)]{phipson} Phipson B., Smyth G.K. Permutation \(p\)-values should never be zero: calculating exact \(p\)-values when permutations are randomly drawn. Stat. Appl. Genet. Mol. Biol. 2010;9(1): Article 39. Available from: \url{https://doi.org/10.2202/1544-6115.1585}
\bibitem[Newman(2003)]{newman} Newman M.E.J. Mixing patterns in networks. Phys. Rev. E (3). 2003;67(2): 026126. Available from: \url{https://doi.org/10.1103/PhysRevE.67.026126}
\bibitem[Cameron and Miller(2015)]{cameronmiller} Cameron A.C., Miller D.L. A practitioner's guide to cluster-robust inference. J. Hum. Resour. 2015;50(2): 317--372. Available from: \url{https://doi.org/10.3368/jhr.50.2.317}
\bibitem[Janisch and Leh\'ericy(2024)]{janisch} Janisch M., Leh\'ericy T. Berry--Esseen-type estimates for random variables with a sparse dependency graph. J. Theoret. Probab. 2024;37(4): 3627--3653. Available from: \url{https://doi.org/10.1007/s10959-024-01363-z}
\bibitem[Chen and Shao(2007)]{chenShao} Chen L.H.Y., Shao Q.M. Normal approximation for nonlinear statistics using a concentration inequality approach. Bernoulli. 2007;13(2): 581--599. Available from: \url{https://doi.org/10.3150/07-BEJ5164}
\bibitem[Goldstein(2005)]{goldstein} Goldstein L. Berry--Esseen bounds for combinatorial central limit theorems and pattern occurrences, using zero and size biasing. J. Appl. Probab. 2005;42(3): 661--683. Available from: \url{https://doi.org/10.1239/jap/1127322019}
\bibitem[Tian et al.(2026)]{tian} Tian P., Yang F., Ding P. Stratified permutational Berry--Esseen bounds and their applications to statistics. Bernoulli. 2026;32(4): 3277--3299. Available from: \url{https://doi.org/10.3150/26-BEJ1988}
\bibitem[Chen et al.(2013)]{chenFangShao} Chen L.H.Y., Fang X., Shao Q.M. From Stein identities to moderate deviations. Ann. Probab. 2013;41(1): 262--293. Available from: \url{https://doi.org/10.1214/12-AOP746}
\bibitem[Hoeffding(1963)]{hoeffding} Hoeffding W. Probability inequalities for sums of bounded random variables. J. Amer. Statist. Assoc. 1963;58(301): 13--30. Available from: \url{https://doi.org/10.1080/01621459.1963.10500830}
\end{thebibliography}
\end{document}